\documentclass[11pt]{article}

\usepackage[utf8]{inputenc}
\usepackage[T1]{fontenc}
\usepackage[margin=0.92in]{geometry}
\usepackage{amsmath,amssymb,bm}
\usepackage{graphicx}
\usepackage{booktabs}
\usepackage{caption}
\usepackage[numbers,super,compress]{natbib}
\usepackage{xcolor}
\usepackage{hyperref}
\usepackage{placeins}

\definecolor{linkblue}{HTML}{2B7CB3}
\hypersetup{
  colorlinks=true,
  linkcolor=linkblue,
  citecolor=linkblue,
  urlcolor=linkblue,
}

\newcommand{\heron}{\textsc{Heron}}
\newcommand{\bbhx}{\textsc{bbhx}}
\newcommand{\eryn}{\textsc{Eryn}}
\newcommand{\phenomd}{\textsc{IMRPhenomD}}
\newcommand{\phenomhm}{\textsc{IMRPhenomHM}}
\newcommand{\Mc}{\mathcal{M}_c}
\newcommand{\Msun}{M_\odot}
\newcommand{\Msrc}{M_{\mathrm{tot,src}}}
\newcommand{\tpre}{t_{\mathrm{pre}}}
\newcommand{\Tobs}{T_{\mathrm{obs}}}
\newcommand{\fedd}{f_{\mathrm{Edd}}}
\newcommand{\degsq}{\mathrm{deg}^2}

\begin{document}

\begin{center}
{\Large\bfseries How LISA can guide telescopes before massive black holes merge\par}
\vspace{0.8em}
{\normalsize
Argyro Sasli$^{1,*}$,
Michael W.\ Coughlin$^{1}$,
Nikolaos Karnesis$^{2}$,
Michael L.\ Katz$^{3}$,
K.\ E.\ Saavik Ford$^{4,5}$,
Barry McKernan$^{4,5}$,
Vuk Mandic$^{1}$, and
Nikolaos Stergioulas$^{6}$
\par}
\vspace{0.6em}
{\footnotesize\itshape
$^{1}$School of Physics and Astronomy, University of Minnesota, Minneapolis, MN 55455, USA\\
$^{2}$Research Center for Astronomy and Applied Mathematics, Academy of Athens, Soranou Efessiou 4, 11527 Athens, Greece\\
$^{3}$Jet Propulsion Laboratory, California Institute of Technology, Pasadena, CA 91109, USA\\
$^{4}$Center for Computational Astrophysics, Flatiron Institute, 162 5th Ave, New York, NY 10010, USA\\
$^{5}$Department of Science, BMCC, City University of New York, New York, NY 10007, USA\\
$^{6}$Department of Physics, Aristotle University of Thessaloniki, 54124 Thessaloniki, Greece\\
$^{*}$Corresponding author: \href{mailto:asasli@umn.edu}{asasli@umn.edu}
\par}
\end{center}
\vspace{0.6em}

\begin{abstract}
\noindent
The brightest electromagnetic counterparts of massive black-hole mergers may be among the hardest to locate before coalescence. Here we investigate how the Laser Interferometer Space Antenna can guide complementary observations with the Argus Optical Array, the Vera C.\ Rubin Observatory, and NewAthena. Argus provides continuous Northern pre-alert photometry, Rubin rapidly tiles the most probable Southern and equatorial sky regions, and NewAthena targets unobscured X-ray counterparts when localization tightens ahead of its slew horizon. Extending our machine-learning-based \heron{} pipeline to six gravitational-wave harmonics, we analyse four simulated binaries in Galactic foregrounds and separate waveform-mismatch bias from intrinsic higher-mode localization gains via well-specified controls. Six hours before merger of a $3\times10^6\,\Msun$ binary at $z=0.5$, higher harmonics remove a $>20^\circ$ off-host bias, shrink the $90\%$ sky area from $316$ to $32\,\degsq$ within minutes on one GPU, and reduce Rubin pointings from $29$ to four, now including the host. Testing $10^6$ simulated stochastic quasar light curves with realistic exposure smearing and weak lensing, we find that higher harmonics increase four-year yields of candidates passing pre-merger chirp and post-merger fading tests by $1.5$--$2.5\times$ ($0.9$--$8.9$ expected events across three formation scenarios).
\end{abstract}


Where should a telescope point in the hours before two massive black holes merge? The Laser Interferometer Space Antenna (LISA) will track inspiralling massive black-hole binaries (MBHBs) at cosmological distances for days to weeks before coalescence\cite{LISA2017, Colpi2024LISA, Klein2016}. If an accreting circumbinary disk surrounds the binary, relativistic orbital motion and gas dynamics may modulate the optical and X-ray emission in step with the accelerating inspiral, followed by prompt post-merger fading and rebrightening driven by gravitational-wave mass-energy loss\cite{Bogdanovic2022, Mangiagli2022, ONeill2009, Haiman2017, Avara2024, Tiwari2025}. Observing the host active galactic nucleus (AGN) before coalescence establishes a direct baseline for these signatures\cite{Kocsis2008, DalCanton2019, Mangiagli2020}, and securing a host galaxy with a measured redshift turns the merger into a bright cosmological standard siren\cite{Tamanini2016, Barausse2020}.

Two distinct obstacles separate LISA telemetry from an actionable pre-merger pointing. First, every MBHB signal is superposed on roughly $3\times 10^7$ Galactic ultra-compact binaries (UCBs). Solving the entire millihertz sky simultaneously via a blocked-Gibbs global fit currently requires days of cluster or multi-GPU computation\cite{Littenberg2023glass, Katz2024}. Our companion study introduced \heron{} for rapid pre-merger detection, closed-form Galactic foreground subtraction, and Bayesian MBHB localization within minutes on a single GPU\cite{Sasli2026HeronPRD}.

The second obstacle is astrophysical and persists even with low-latency inference: a trade-off between gravitational-wave localizability and electromagnetic brightness. Under dominant $(\ell, m) = (2,2)$ templates, lower-mass binaries sweep through LISA's sensitive millihertz band days before merger and localize well, yet even near Eddington accretion their optical nuclei are faint beyond $z \simeq 1$. Conversely, luminous quasars powered by $10^6\text{--}10^7\,\Msun$ binaries shine brightly in optical and X-ray bands, but their quadrupole frequency remains below $0.5\,\mathrm{mHz}$ until shortly before merger, leaving broad sky areas, strong distance--inclination degeneracies, and competing sky modes\cite{Marsat2021, Mangiagli2022}.

Prior studies established the value of higher gravitational-wave harmonics for LISA multi-messenger astronomy: Mangiagli et al.\cite{Mangiagli2022} performed zero-noise Bayesian six-mode localization for standard sirens across optical, radio, and X-ray facilities, and Piro et al.\cite{Piro2023} modelled exposure-dependent Athena WFI pre-merger tiling using higher-harmonic Fisher forecasts. Here we bridge those idealized studies and live observatory operations. Keeping \heron{}'s trained neural networks fixed, we extend its Bayesian stage to six harmonics (\phenomhm{}) on foreground-contaminated data streams with instrumental noise, unresolved confusion, and bright Galactic binaries; isolate template-mismatch bias from intrinsic higher-mode statistical precision via well-specified controls; convert posteriors directly into North--South optical and X-ray observing plans for Rubin\cite{Ivezic2019, Andreoni2022}, Argus\cite{Law2022argus}, and slew-limited NewAthena\cite{Piro2023}; fold in weak gravitational lensing\cite{Hirata2010, Cusin2021} and photometric-redshift uncertainty; and empirically calibrate optical candidate-host selection inside $10^6$ simulated stochastic quasar light curves across $10{,}000$ synthetic binaries per formation channel.

\begin{figure}[!t]
\centering
\includegraphics[width=0.92\linewidth]{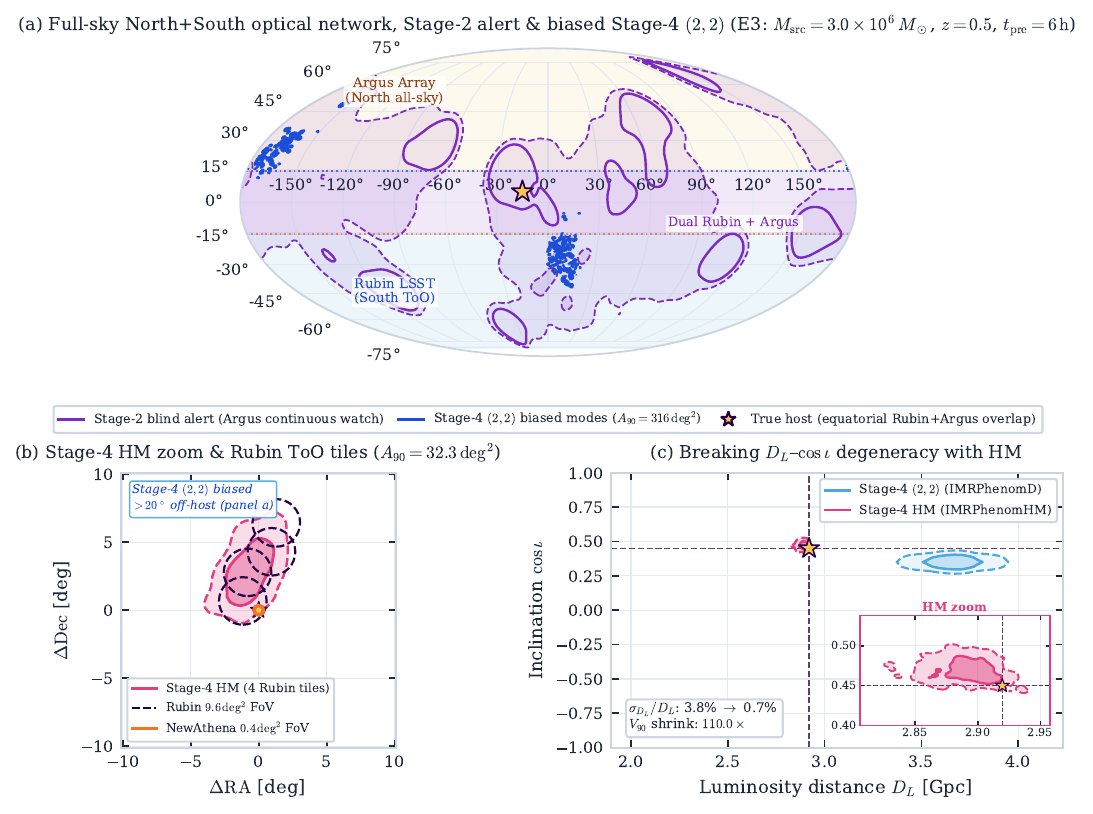}
\caption{\textbf{Pre-merger localization of E3 with and without higher harmonics.}
Gold stars mark the injected values.
\textbf{a}, The initial \heron{} alert (purple) and quadrupole-only localization (blue, plotted on the exact $720\times 360$ equal-area metric grid) over the Argus and Rubin footprints.
\textbf{b}, Six-mode localization (pink) and four proposed Rubin fields (dashed circles, spherical union $33.4\,\degsq$). The orange circle shows the NewAthena WFI field of view ($0.4\,\degsq$) centred on the host.
\textbf{c}, Joint posteriors for luminosity distance and inclination with (pink, inset zoom showing the $0.74\%$ marginal constraint) and without (blue) higher modes.
Solid and dashed contours enclose $50\%$ and $90\%$ of the probability, respectively.}
\label{fig:skymaps}
\end{figure}

\section*{Higher modes change where a telescope would point}

Six hours before merger, the quadrupole-only analysis of binary E3 places the most probable sky positions more than $20^\circ$ from the simulated host and overestimates its luminosity distance (Fig.~\ref{fig:skymaps}a,c). When we include higher modes, the posterior collapses onto the true sky mode and the third proposed Rubin field encloses the host (Fig.~\ref{fig:skymaps}b). The sky area $A_{90}$ shrinks by an order of magnitude and, combined with the tighter distance constraint, reduces the gravitational-wave comoving volume $V_{90}$ by two orders of magnitude (Table~\ref{tab:live_benchmarks}).

We analyse four simulated unequal-mass binaries, including E3 at two epochs, keeping the trained \heron{} Stage~1--3 weights fixed and fitting \phenomd{} and \phenomhm{} to the identical foreground-cleaned data stream (Methods). Because real astrophysical binaries emit higher harmonics, comparing $(2,2)$ and six-mode fits on six-mode signals measures the combined operational impact of removing waveform-mismatch bias and adding higher-mode Fisher information. To separate these two effects cleanly, we also run well-specified $(2,2)$-on-$(2,2)$ Bayesian controls across duplicate random restarts on the identical noise and foreground realizations (Methods, Extended Data Table~\ref{tab:ext_controls_cal}).

In benchmark E3 six hours before merger, the unmodelled higher harmonics carry an orthogonal signal-to-noise ratio exceeding $200$, explaining why the mismatched $(2,2)$ fit inflates $A_{90}$ by sixfold and drifts off-host. Yet even in the well-specified $(2,2)$-on-$(2,2)$ control, where the sky area tightens substantially, the quadrupole posterior still concentrates in reflected constellation-frame sky modes rather than the true host. Higher harmonics therefore provide both an unbiased global mode lock and a direct statistical compression of sky area and comoving volume. In benchmark E1, both models yield compact sky areas, yet the quadrupole fit places nearly all probability outside Rubin's footprint whereas six modes shift the posterior cleanly into the Southern sky. For the most massive binary E4, where unmodelled higher-mode power is largest, the mismatched quadrupole fit fails to converge even under extended sampling, whereas both the well-specified $(2,2)$ control and the six-mode fit converge cleanly---with six modes compressing the comoving volume by nearly two orders of magnitude relative to the well-specified quadrupole control and reducing Rubin coverage to a single field (Table~\ref{tab:live_benchmarks}, Extended Data Table~\ref{tab:ext_controls_cal}).

\begin{table}[!t]
\centering
\caption{\textbf{Pre-merger localization and Rubin coverage for simulated LISA binaries.}
Paired quadrupole-only $(2,2)$ and six-mode (HM) Bayesian fits to six-mode \phenomhm{} signals generated with \bbhx{}\cite{Katz2020BBHx} in instrumental noise, Galactic confusion, and $30$ resolved Galactic binaries (full injection parameters and well-specified $(2,2)$ controls in Extended Data Table~\ref{tab:ext_controls_cal}). $A_{90}$ and $V_{90}$ enclose $90\%$ of the gravitational-wave posterior probability on the sky and in comoving volume (before weak lensing); unsmoothed fine-grid $A_{90}$, weak-lensing volumes, host magnitudes, and AGN contaminant counts appear in Extended Data Table~\ref{tab:ext_host_counts}. Visible probability is the fraction inside Rubin's footprint; field counts cover $90\%$ of that visible fraction under \textsc{HEALPix} ($\mathrm{NSIDE}=128$) greedy tiling.}
\label{tab:live_benchmarks}
\footnotesize
\setlength{\tabcolsep}{4.6pt}
\begin{tabular}{@{}lccccccccc@{}}
\toprule
Case ($\tpre$) & $\Msrc$ & $z$ & $\rho_{\mathrm{HM}}$ & Model & $A_{90}$ & $\sigma_{D_L}/D_L$ & $V_{90}$ & Visible prob. & Rubin fields \\
 & [$10^6\,\Msun$] &  &  &  & [$\degsq$] & [\%] & [$\mathrm{Mpc}^3$] & (Rubin) & ($90\%$ vis.) \\
\midrule
E1 ($24\,\mathrm{h}$)$^\ddagger$ & $0.5$ & $1.0$ & $155.8$ & $(2,2)$ & $18.6$ & $7.1$ & $3.19\times 10^7$ & $0.9\%$ & $1$ \\
 & & & & HM & $\mathbf{15.1}$ & $\mathbf{5.7}$ & $\mathbf{1.76\times 10^7}$ & $\mathbf{100\%}$ & $\mathbf{2}$ \\[2pt]
E2 ($6\,\mathrm{h}$) & $1.5$ & $1.0$ & $253.4$ & $(2,2)$ & $60.8$ & $8.7$ & $8.18\times 10^7$ & $100\%$ & $10$ \\
 & & & & HM & $\mathbf{42.2}$ & $\mathbf{7.4}$ & $\mathbf{4.47\times 10^7}$ & $\mathbf{100\%}$ & $\mathbf{6}$ \\[2pt]
E3 ($24\,\mathrm{h}$) & $3.0$ & $0.5$ & $239.1$ & $(2,2)$ & $97.7$ & $3.1$ & $1.68\times 10^7$ & $99\%$ & $15$ \\
 & & & & HM & $\mathbf{79.4}$ & $\mathbf{1.6}$ & $\mathbf{6.64\times 10^6}$ & $\mathbf{99\%}$ & $\mathbf{10}$ \\[2pt]
E3 ($6\,\mathrm{h}$) & $3.0$ & $0.5$ & $611.3$ & $(2,2)$ & $315.9$ & $3.8$ & $1.25\times 10^8$ & $55\%$ & $29$ \\
 & & & & HM & $\mathbf{32.3}$ & $\mathbf{0.7}$ & $\mathbf{1.13\times 10^6}$ & $\mathbf{100\%}$ & $\mathbf{4}$ \\[2pt]
E4 ($1\,\mathrm{h}$) & $8.0$ & $0.5$ & $1551.7$ & $(2,2)^\dagger$ & $746.0$ & $7.7$ & $6.16\times 10^8$ & $83\%$ & $100$ \\
 & & & & HM & $\mathbf{5.73}^\S$ & $\mathbf{1.1}$ & $\mathbf{2.38\times 10^5}$ & $\mathbf{100\%}$ & $\mathbf{1}$ \\
\bottomrule
\end{tabular}
\par\smallskip
\begin{minipage}{\linewidth}
\scriptsize\raggedright
All HM fits converged in $5.2\text{--}11.0\,\mathrm{min}$ on one RTX~2080~Ti GPU ($\max\hat{R}\leq 1.033$, $\mathrm{ESS}\geq 1{,}889$, $1.93\times$ per-step likelihood cost vs.\ $(2,2)$).\par
$^\dagger$Unconverged mismatched fit ($\hat{R}=2.32$; longer restart $\hat{R}=1.33$), zero samples on the true sky mode; diagnostic only (well-specified $(2,2)$ control converges to $127\,\degsq$, Extended Data Table~\ref{tab:ext_controls_cal}).\par
$^\ddagger$At $\fedd=0.5$, E1 ($r=26.4$) is fainter than Rubin's $180\,\mathrm{s}$ single-visit depth ($r=25.5$); field counts quantify sky coverage alone.\par
$^\S$Canonical $720\times 360$ Gaussian-smoothed grid; unsmoothed $1440\times 720$ and \textsc{HEALPix} ($\mathrm{NSIDE}=256$) areas are $1.71$ and $1.84\,\degsq$ (vs.\ $1.34\,\degsq$ Fisher ellipse).
\end{minipage}
\end{table}

Two physical mechanisms drive these localization improvements\cite{Porter2008, London2018PhenomHM}. During a quasi-circular inspiral, a multipole with azimuthal index $m$ radiates at roughly $m/2$ times the quadrupole frequency, allowing $m>2$ modes from massive binaries to enter LISA's most sensitive band earlier and experience stronger finite-arm-length and orbital-response modulations. Simultaneously, relative mode amplitudes break the inclination--distance degeneracy, enabling sky-position disambiguation across LISA's eight-fold constellation symmetry\cite{Marsat2021}.

\begin{figure}[!t]
\centering
\includegraphics[width=\linewidth]{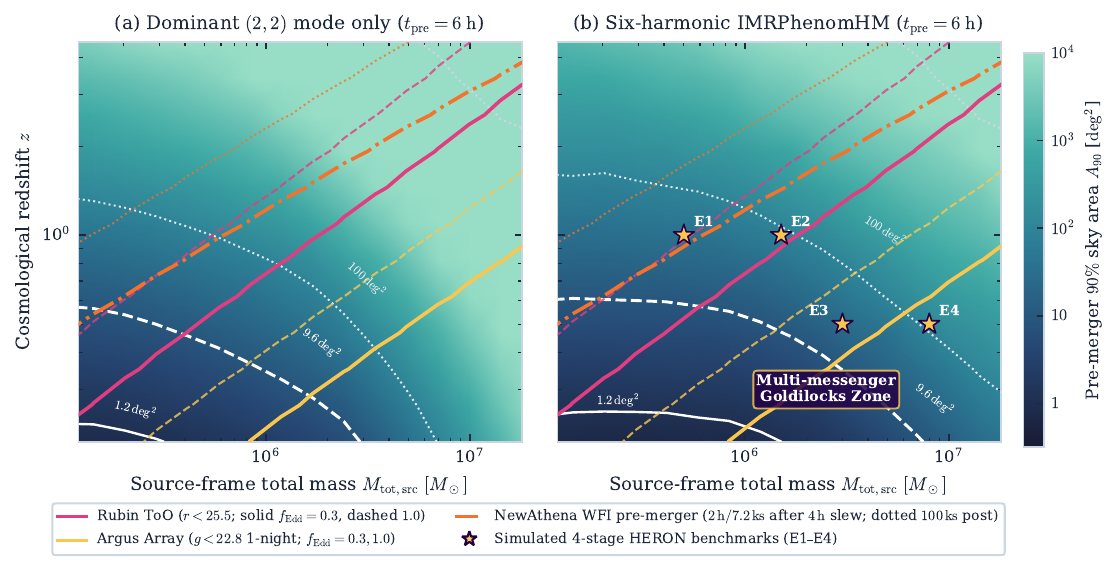}
\caption{\textbf{Pre-merger sky localization and electromagnetic detection limits.}
Median forecast $A_{90}$ across $100$ isotropic sky and binary orientations at $q=0.4$ ($\chi_1=0.3$, $\chi_2=-0.2$), six hours before merger. \textbf{a}, Quadrupole only (\phenomd{}). \textbf{b}, Six modes (\phenomhm{}). White contours mark three NewAthena fields ($1.2\,\degsq$), one Rubin field ($9.6\,\degsq$), and $100\,\degsq$. Pink and gold curves show Rubin ($r<25.5$) and Argus ($g<22.8$) detection horizons at $\fedd=0.3$ (solid) and $1.0$ (dashed). Orange curves show NewAthena WFI limits for a $2\,\mathrm{h}$ pre-merger exposure after a $4\,\mathrm{h}$ slew (dash-dotted) and a $100\,\mathrm{ks}$ post-merger exposure (dotted). Stars mark the masses and redshifts of simulated benchmarks E1--E4 (epochs in Table~\ref{tab:live_benchmarks}).}
\label{fig:goldilocks}
\end{figure}

To map how these gains span mass and redshift without orientation artifacts, we evaluate cutoff-masked GPU Fisher forecasts across $100$ isotropic random sky and binary orientations at every grid cell (Methods, Fig.~\ref{fig:goldilocks}). Including higher harmonics shifts the single-Rubin-field ($9.6\,\degsq$) and three-NewAthena-field ($1.2\,\degsq$) contours strongly toward higher masses, opening a multi-messenger \emph{Goldilocks zone} around source-frame masses of $10^6\text{--}10^7\,\Msun$ at $z \lesssim 1.2$ where bright optical and X-ray emission overlaps compact pre-merger sky areas.

\section*{From a sky map to a North--South optical and X-ray observing plan}

\begin{figure}[!t]
\centering
\includegraphics[width=\linewidth]{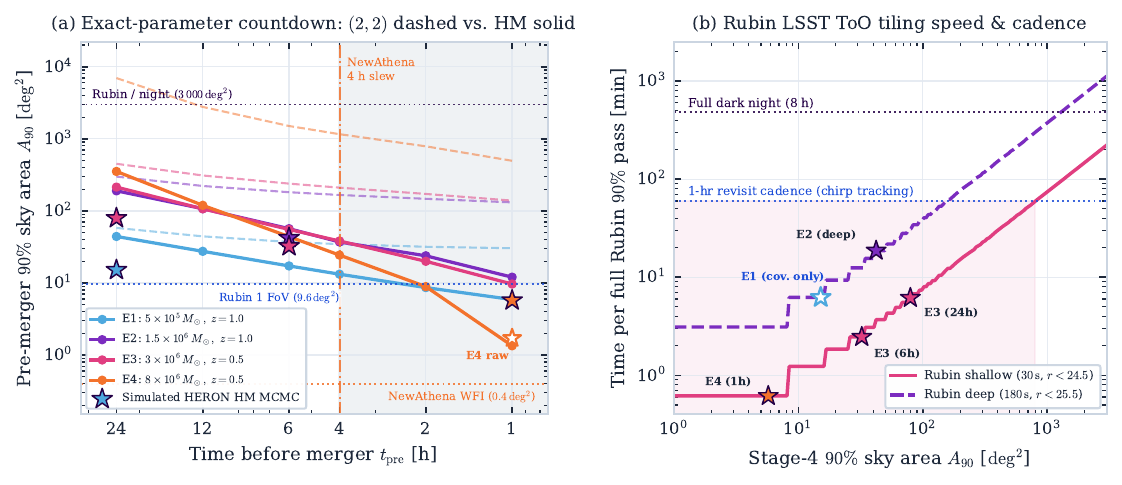}
\caption{\textbf{Pre-merger localization countdown, slew horizon, and Rubin tiling cadence.}
\textbf{a}, Exact-parameter single-mode GPU Fisher evolution of $A_{90}(\tpre)$ for benchmarks E1--E4 under $(2,2)$ (dashed) and six-mode \phenomhm{} (solid), overlaid with all five simulated \heron{} HM MCMC posteriors (filled stars; open orange star marks unsmoothed fine-grid E4). Shaded region indicates NewAthena's $4\,\mathrm{h}$ slew latency; dotted lines mark Rubin nightly coverage ($3\,000\,\degsq$), one Rubin field ($9.6\,\degsq$), and one NewAthena field ($0.4\,\degsq$).
\textbf{b}, Wall time per full Rubin $90\%$ pass versus $A_{90}$ in shallow ($30\,\mathrm{s}$) and deep ($180\,\mathrm{s}$) modes, placing each benchmark on the exposure depth required by its apparent magnitude (open star marks E1 sky coverage only).}
\label{fig:countdown}
\end{figure}

Turning a pre-merger sky map into detections depends on how much sky each facility can cover while the host remains detectable (Figs.~\ref{fig:skymaps} and~\ref{fig:countdown}). We organize follow-up into three complementary tiers matched to alert latency, field of view, and slew constraints (Extended Data Table~\ref{tab:ext_setup}).

\textbf{Tier~1: Archival and post-alert Northern monitoring (Argus Optical Array).} Argus monitors the accessible Northern sky continuously during dark nights without target-of-opportunity slewing\cite{Law2022argus}. Archival images recorded prior to a LISA alert therefore provide an immediate multi-night pre-merger baseline for bright Northern and equatorial AGNs. Practical cadence is set by host flux and exposure integration: hourly stacks resolve orbital modulation cleanly for the brightest low-redshift quasars, whereas at $z \simeq 0.5$ one-hour integration attenuates the faster orbital cycles of E3 and leaves E3 near the single-night stack limit (Methods, Extended Data Table~\ref{tab:ext_drw}).

\textbf{Tier~2: Rapid Southern and equatorial tiling (Vera C.\ Rubin Observatory).} Rubin pairs a wide field of view with deep single-epoch sensitivity across the Southern and equatorial sky\cite{Ivezic2019, Andreoni2022}. Together, Rubin and Argus access both hemispheres with an equatorial overlap band (Fig.~\ref{fig:skymaps}a), providing complementary longitude and seasonal coverage. Comparing models requires tracking both visible probability and pointing count (Table~\ref{tab:live_benchmarks}). For E3 six hours before merger, the quadrupole map leaves nearly half the posterior outside Rubin's footprint and demands $29$ pointings for the remainder (missing the host), whereas six modes place the entire posterior inside Rubin's footprint and cover it in four fields enclosing the host. Across all four detectable six-mode cases, a full pass finishes well under an hour in the exposure mode matched to each host's brightness (shallow $30\,\mathrm{s}$ for E3 and E4; deep $180\,\mathrm{s}$ for E2; Fig.~\ref{fig:countdown}b), enabling sub-hourly revisits on the final night.

\textbf{Tier~3: Slew-limited X-ray targeting (NewAthena WFI).} Soft X-rays penetrate nuclear dust that obscures a large fraction of optical AGNs\cite{Bogdanovic2022, Piro2023}. However, NewAthena's narrow field of view and multi-hour repointing forbid pre-merger acquisition inside the final four hours (Fig.~\ref{fig:countdown}a) and enforce a strict per-field on-source exposure budget that also depends on alert downlink latency and photon-limited sensitivity scaling (Methods). Source brightness, integration time, and posterior sky area act as separate bottlenecks: six hours before merger, E3 easily exceeds the slew-limited flux threshold yet spans far more than three WFI fields. Pre-merger NewAthena locks therefore require either tighter early localization (reached by closer or higher-SNR mergers in our population forecasts) or targeted pointing onto optically pre-ranked candidates, reserving later-localizing mergers for deep post-merger follow-up.

\section*{Optical variability narrows candidate hosts before and after merger}

\begin{figure}[!t]
\centering
\includegraphics[width=0.92\linewidth]{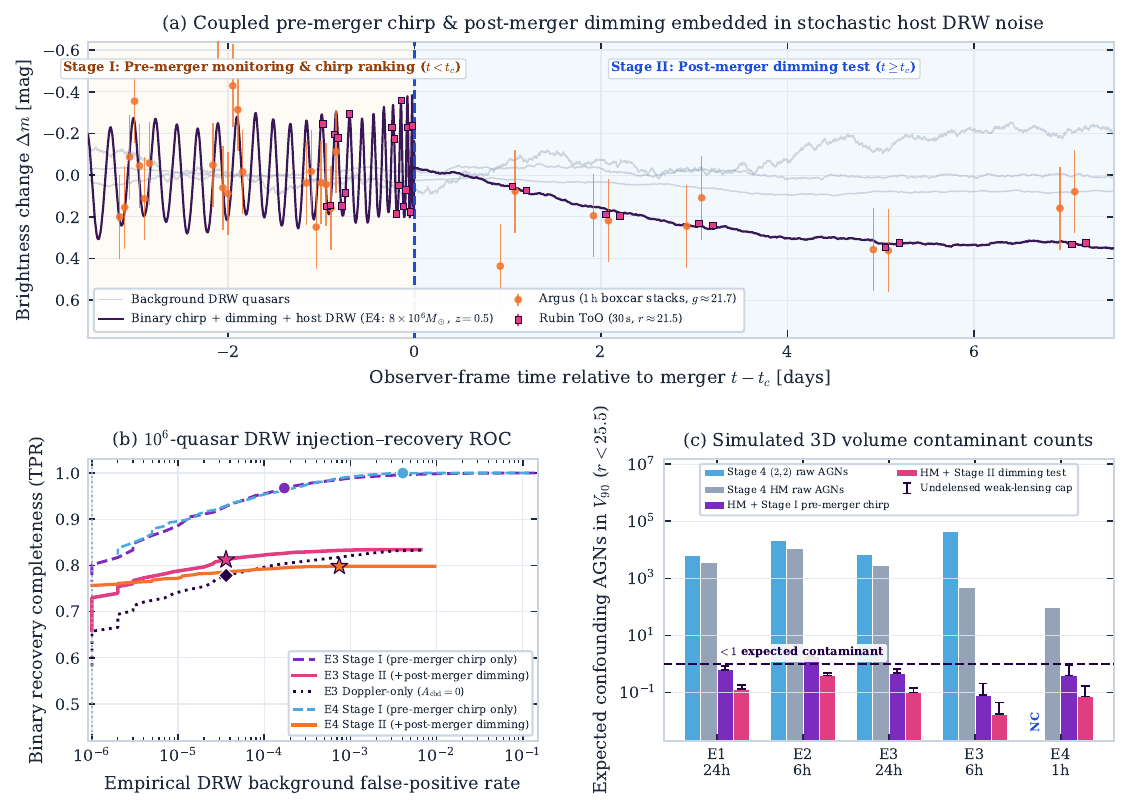}
\caption{\textbf{Pre-merger chirp ranking (Stage~I) and post-merger fading (Stage~II) in AGN light curves.}
\textbf{a}, Simulated Argus ($1\,\mathrm{h}$ boxcar-integrated $g$-band stacks) and Rubin ($30\,\mathrm{s}$ $r$-band visits) light curves for E4 across the exact $[-3.5, +7.5]\,\mathrm{d}$ benchmark cadence in host DRW noise, alongside three background quasars.
\textbf{b}, Empirical $10^6$-quasar DRW + flaring-AGN ROC curves (with $1\,\mathrm{h}$ Argus boxcar smearing and isotropic inclinations; zero-hit bins censored at $10^{-6}$) for Stage~I (dashed), Stage~II (solid), and Doppler-only ($A_{\mathrm{cbd}}=0$, dotted), with fixed-threshold operating points marked on all five curves (Extended Data Table~\ref{tab:ext_drw}).
\textbf{c}, Expected AGN contaminants ($r<25.5$) inside simulated 3D volumes $V_{90}$ (GW-only bars with upward caps showing undelensed weak lensing; `NC' marks the unconverged E4 $(2,2)$ fit) relative to $N_{\mathrm{FP}}=1$.}
\label{fig:lightcurves}
\end{figure}

Even the compressed six-mode error volume of E3 encloses hundreds of Rubin-detectable AGNs before weak lensing---and over a thousand once cosmological weak-lensing distance dispersion\cite{Hirata2010, Cusin2021} is included (Extended Data Table~\ref{tab:ext_host_counts})---each varying stochastically as a damped random walk (DRW)\cite{Kelly2009, MacLeod2010, Graham2017}. Because pre-merger ranking and post-merger fading tests draw on different causal information and astrophysical assumptions, we separate host selection strictly into two stages (Fig.~\ref{fig:lightcurves}a).

\textbf{Stage~I: Pre-merger chirp ranking ($t < t_c$).} Because cosmic redshift cancels identically between observer-frame time to coalescence and the detector-frame chirp mass measured by LISA (Methods), a linearly detrended matched filter in relative flux ranks monitored AGNs without requiring prior host redshifts, testing whether optical variability tracks relativistic Doppler beaming of the secondary minidisk\cite{DOrazio2015, Haiman2017} and circumbinary-disk modulation\cite{Bowen2017, Duffell2020, Tiede2022, Avara2024, Tiwari2025}.

\textbf{Stage~II: Post-merger fading test ($t \ge t_c$).} Over the week following coalescence, we test whether each Stage-I candidate fades relative to its chirp-subtracted pre-merger baseline, as predicted when gravitational-wave mass-energy loss launches a rarefaction wave through the inner disk\cite{ONeill2009, Bogdanovic2022}.

We calibrate background rejection empirically via Monte Carlo injection--recovery on $10^6$ simulated stochastic and flaring quasars against isotropically inclined binaries embedded in host DRW noise with exact one-hour Argus exposure integration (Fig.~\ref{fig:lightcurves}b, Extended Data Table~\ref{tab:ext_drw}; Methods). Requiring a post-merger fade lowers background contamination by roughly a factor of five while retaining approximately four-fifths of true simulated hosts. Separating facility cadences shows that Rubin's sub-percent-to-few-percent photometry drives chirp and fading recovery at $z \simeq 0.5$, whereas Argus alone requires brighter, lower-redshift hosts and serves primarily to supply archival pre-alert baselines at $z \simeq 0.5$. Testing a broad physical emission grid (Extended Data Table~\ref{tab:ext_drw}) clarifies a key astrophysical requirement: optical chirp ranking succeeds whenever circumbinary-disk modulation or UV-irradiated optical minidisk emission produces roughly $8\text{--}15\%$ fractional flux variations (even with an arbitrary circumbinary phase), but fails if the optical band reflects pure Rayleigh--Jeans thermal emission from a small minidisk alone, if host-galaxy starlight heavily dilutes the nucleus, or if post-merger fading unfolds over timescales much longer than our one-week post-merger baseline.

Combining these $10^6$-quasar rates with the bolometric quasar luminosity function\cite{Hopkins2007, Shen2020} across our simulated 3D volumes demonstrates why higher harmonics are essential even in the presence of cosmological weak lensing (Fig.~\ref{fig:lightcurves}c, Extended Data Table~\ref{tab:ext_host_counts}). Under quadrupole-only localization, E3's displaced volume leaves multiple contaminants even after Stage~II. Under six-mode localization, both E3 and E4 drop cleanly below one expected contaminant in Stage~I and well below unity after Stage~II, remaining below unity even after adding undelensed weak lensing (which enlarges $V_{90}$ by $2.3\text{--}2.6\times$), adopting the steeper Shen et al.\cite{Shen2020} luminosity function, or shortening background DRW timescales according to black-hole mass scaling\cite{Burke2021}. Two practical constraints govern operational host selection: strictly causal sequential scoring at earlier alert epochs (`24h` and `6h`) incurs lower completeness and a higher family-wise false-alarm rate before final-night Rubin visits accumulate (Extended Data Table~\ref{tab:ext_drw}), and applying photometric redshifts rather than spectroscopic redshifts widens the candidate shell by an order of magnitude while keeping Stage-II contamination below unity for E3 and E4. Crucially, even with zero prior host redshifts, Stage-I chirp ranking over the full 2D sky cone of E3 compresses $>10^5$ line-of-sight AGNs down to roughly two to three dozen candidates, well within the multiplexing capacity of rapid spectroscopic follow-up (Extended Data Table~\ref{tab:ext_host_counts}).

\section*{Four-year forecasts across black-hole formation histories}

To forecast four-year LISA mission yields with tight statistical precision, we simulate $10{,}000$ synthetic binaries for each of three standard massive black-hole formation channels\cite{Barausse2012, Klein2016, Mangiagli2022}: light Population~III seeds (\texttt{PopIII}), delayed heavy seeds (\texttt{Q3-d}), and rapidly coalescing heavy seeds (\texttt{Q3-nod}). We empirically benchmark our cutoff-masked GPU Fisher localization model against nine converged well-specified Bayesian six-mode posteriors spanning $\rho \in [36, 1552]$ and $q \in [0.40, 0.85]$ (Methods, Extended Data Table~\ref{tab:ext_controls_cal}). Because Fisher-to-MCMC scaling choices could in principle bias model comparisons, we evaluate full yields under symmetric unit multipliers, symmetric SNR-tiered floors, and empirically calibrated multipliers with undelensed cosmological weak lensing folded directly into every binary's distance uncertainty; across all prescriptions, the higher-harmonic gain in Stage-II candidates varies by less than $5\%$, establishing that the improvement is physical rather than a calibration artifact (Extended Data Table~\ref{tab:ext_controls_cal}).

\begin{figure}[!t]
\centering
\includegraphics[width=\linewidth]{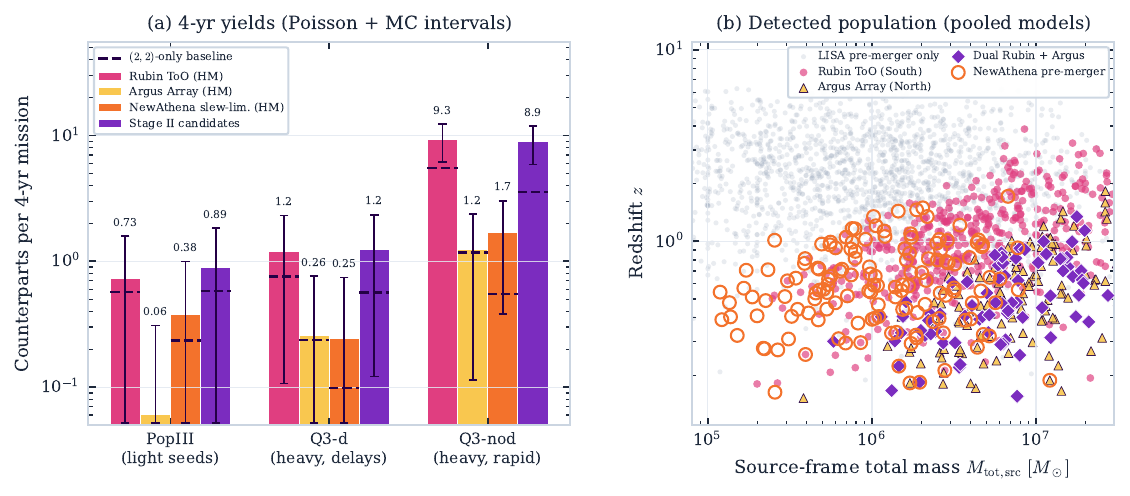}
\caption{\textbf{Four-year LISA multi-messenger forecasts across black-hole formation models.}
\textbf{a}, Expected four-year yields (with $68\%$ combined Poisson and Monte Carlo bars) from $10{,}000$ binaries per channel under six-mode \phenomhm{} including weak lensing across \texttt{PopIII}, \texttt{Q3-d}, and \texttt{Q3-nod}\cite{Klein2016, Mangiagli2022}, showing Rubin ToO (pink), Northern Argus (gold), slew-limited pre-merger NewAthena (orange), and Stage~II candidates (violet); dashed horizontal bars mark fair $(2,2)$-only baselines for every facility (exact values, epistemic standard errors, and paired ratio intervals in Table~\ref{tab:yields}).
\textbf{b}, Stratified mass--redshift distribution pooled across all three seed models contrasting LISA-only detections (grey) with Southern Rubin (pink), Northern Argus (gold triangles), dual Rubin+Argus access (violet diamonds), and slew-limited pre-merger NewAthena locks (open orange rings).}
\label{fig:yields}
\end{figure}

\begin{table}[!t]
\centering
\caption{\textbf{Four-year LISA multi-messenger forecasts across massive black-hole formation models.} Expected four-year rates ($\pm$ epistemic Monte Carlo standard error across $N=10{,}000$ binaries per channel, with $[16\%, 84\%]$ aleatory Poisson mission-count predictive intervals in brackets for Stage~II) incorporating empirical MCMC-calibrated Fisher localization, undelensed weak lensing, fair $(2,2)$ Argus baselines, exact event-level independent facility duty-cycle unions, strict per-tile slew-limited NewAthena exposures ($T_{\mathrm{avail}} \ge 0.5\,\mathrm{h/tile}$), and $10^6$-quasar DRW rates (Methods; symmetric-multiplier, pre-merger-$V_{90}$, Shen+2020, Burke+2021, and NewAthena latency ablations in Extended Data Tables~\ref{tab:ext_pop_joint} and~\ref{tab:ext_controls_cal}). Stage~I requires $N_{\mathrm{FP,pre}} < 1$ inside pre-merger $V_{90}$; Stage~II evaluates $N_{\mathrm{FP,conf}} < 1$ inside post-merger $V_{90,\mathrm{post}}$ intersected with the pre-merger monitored sky, weighted by the $0.81$ dimming-test completeness (purity-weighted unique-host yields $\sum p_{\mathrm{cov}}\,e^{-N_{\mathrm{FP}}}$ match within $5\%$: $0.87$, $1.19$, and $8.52$).}
\label{tab:yields}
\footnotesize
\setlength{\tabcolsep}{3.5pt}
\resizebox{\linewidth}{!}{%
\begin{tabular}{@{}lccccc@{}}
\toprule
Seed model & Rubin ToO & Argus Array & NewAthena (pre)$^\dagger$ & Stage~I pre-merger & Stage~II passing \\
($N_{4\mathrm{yr}}$ in window) & $(2,2) \to \mathrm{HM}$ & $(2,2) \to \mathrm{HM}$ & $(2,2) \to \mathrm{HM}$ & $N_{\mathrm{FP,pre}}<1$ & dimming test$^\ddagger$ \\
\midrule
\texttt{PopIII} ($180$) & $0.57 \to \mathbf{0.73}\pm0.08$ & $0.05 \to \mathbf{0.06}\pm0.02$ & $0.23 \to \mathbf{0.38}\pm0.06$ & $0.48 \to \mathbf{0.80}\pm0.09$ ($1.7\times$) & $0.58 \to \mathbf{0.89}\pm0.08$ $[0\text{--}2]$ ($1.5\times$) \\
\texttt{Q3-d} ($32$)    & $0.75 \to \mathbf{1.21}\pm0.04$ & $0.24 \to \mathbf{0.26}\pm0.02$ & $0.10 \to \mathbf{0.25}\pm0.02$ & $0.26 \to \mathbf{0.80}\pm0.04$ ($3.1\times$) & $0.56 \to \mathbf{1.23}\pm0.04$ $[0\text{--}2]$ ($2.2\times$) \\
\texttt{Q3-nod} ($480$) & $5.52 \to \mathbf{9.26}\pm0.47$ & $1.17 \to \mathbf{1.24}\pm0.17$ & $0.55 \to \mathbf{1.70}\pm0.20$ & $1.98 \to \mathbf{5.58}\pm0.38$ ($2.8\times$) & $3.57 \to \mathbf{8.91}\pm0.42$ $[6\text{--}12]$ ($2.5\times$) \\
\bottomrule
\end{tabular}%
}
\par\smallskip
\begin{minipage}{\linewidth}
\scriptsize\raggedright
$^\dagger$Post-merger $100\,\mathrm{ks}$ NewAthena yields are $12.2$, $7.1$, and $84.2$ across \texttt{PopIII}, \texttt{Q3-d}, and \texttt{Q3-nod}; adding $2\text{--}4\,\mathrm{h}$ downlink/alert latency reduces pre-merger \texttt{Q3-nod} locks from $1.70$ to $0.72$ (Extended Data Table~\ref{tab:ext_pop_joint}).\par
$^\ddagger$Paired bootstrap $95\%$ confidence intervals on Stage~II HM/$(2,2)$ ratios are $1.54\times\,[1.36, 1.76]$ (\texttt{PopIII}), $2.18\times\,[2.05, 2.35]$ (\texttt{Q3-d}), and $2.50\times\,[2.24, 2.82]$ (\texttt{Q3-nod}); Stage~I ratios are $1.67\times\,[1.42, 2.01]$, $3.05\times\,[2.69, 3.49]$, and $2.82\times\,[2.39, 3.45]$.
\end{minipage}
\end{table}

Across all three formation scenarios, six-harmonic inference shrinks pre-merger sky areas and comoving volumes for massive binaries (median $2.9\times$ area and $7.3\times$ volume reduction at $6\,\mathrm{h}$ for $\Msrc \ge 10^6\,\Msun$ in \texttt{Q3-nod}) and raises four-year yields of candidates passing pre-merger chirp ranking by $1.7\text{--}3.1\times$ and post-merger fading tests by $1.5\text{--}2.5\times$ (Fig.~\ref{fig:yields}, Table~\ref{tab:yields}). For light seeds and delayed heavy seeds, expected Stage-II yields reach roughly one event per mission (though aleatory Poisson count intervals still include zero), while rapid heavy-seed coalescence delivers roughly six to twelve events over four years (purity-weighted unique-host yields $0.87$, $1.19$, and $8.52$). Rubin dominates optical pre-merger detections while Argus closes the Northern sky gap for bright low-redshift quasars (Fig.~\ref{fig:yields}b). Enforcing strict per-tile slew-limited integration keeps pre-merger NewAthena detections at the $\sim 0.25\text{--}1.7$ level (dropping by roughly half under $2\text{--}4\,\mathrm{h}$ alert-downlink latency or photon-limited scaling), whereas deep $100\,\mathrm{ks}$ post-merger follow-up detects an order of magnitude more X-ray counterparts once merger locations are finalized.

\section*{Discussion}

For an observer, the most decisive effect of higher gravitational-wave harmonics can be a qualitative change in where a telescope points. In benchmark E3 six hours before merger, a Rubin campaign guided by a quadrupole-only map would have searched regions displaced by more than $20^\circ$ from the host, and even an idealized quadrupole-only signal remains vulnerable to constellation-frame sky reflections. Extending \heron{}'s Bayesian inference to six harmonics restores unbiased pointing onto the host within minutes on a single GPU and reduces the Rubin budget to four fields, allowing repeated optical visits on the final night.

Our results complement earlier zero-noise six-mode standard-siren studies\cite{Mangiagli2022} and higher-harmonic X-ray tiling forecasts\cite{Piro2023} by tracking realistic Galactic foregrounds, weak gravitational lensing, and empirical quasar variability across a coordinated North--South optical and X-ray network. For wide-field optical surveys, a few-pointing sky map suffices to monitor every candidate AGN inside the error region whenever the host is bright enough to resolve orbital modulation. For narrow-field X-ray instruments such as NewAthena, per-field integration time after the slew, alert-downlink latency, flux sensitivity, and sky-area coverage act as distinct bottlenecks: early alerts at $24\,\mathrm{h}$ remain resilient to multi-hour downlink delays, whereas late alerts inside $6\,\mathrm{h}$ leave little margin before coalescence.

Astrophysical emission uncertainties dominate the error budget beyond the spread among black-hole seed models. Our physical sensitivity matrix shows that optical chirp identification depends strongly on whether circumbinary-disk modulation or non-thermal/UV-irradiated optical minidisk emission reaches the $\sim 8\text{--}15\%$ level\cite{Duffell2020, Avara2024, Tiwari2025}, and post-merger fading recovery drops sharply if optical continuum dimming unfolds more slowly than our one-week window or is absent ($\delta_{\mathrm{dim}}=0$, reverting to Stage~I). Turning any passing candidate into a cosmological standard siren also requires a secure unique host association and a spectroscopic redshift---readily achievable by directing multi-object spectrographs at the few dozen Stage-I candidates inside a six-mode 2D sky cone. On the gravitational-wave side, our Bayesian benchmarks focus on aligned-spin, quasi-circular binaries; future extensions incorporating spin-induced orbital precession\cite{Apostolatos1994}, disk-induced apsidal precession\cite{Tiede2024}, and residual eccentricity will quantify how additional waveform modulations further break sky degeneracies.

Finally, the same \heron{}, Rubin, and Argus infrastructure suggests a complementary reverse-search regime in which optical variability lowers sub-threshold LISA detection thresholds (Extended Data Fig.~\ref{fig:ext_joint}, Methods). Under illustrative frequentist trial-factor scenarios, pairing LISA matched-filter searches with optical chirp priors brings pre-merger alerts for ultra-massive quasars forward by hours relative to both canonical and idealized blind thresholds. Analogously, optically measured sky positions and orbital periods for short-period eclipsing Galactic double white dwarfs\cite{Korol2017, Burdge2019, Kupfer2024, Shah2012} lower \heron{} Stage~3's $\mathcal{F}$-statistic detection threshold on simulated \textsc{gbgpu}\cite{Cornish2007, Katz2022GBGPU} waveforms, providing a geometric gravitational-wave horizon upper bound of $2.4\text{--}6.2\times$ more thin-disk multi-messenger systems prior to optical magnitude and extinction cuts.

\clearpage
\section*{Methods}

\subsection*{Four-stage \heron{} pipeline, six-harmonic Stage~4, and well-specified controls}
All five pre-merger cases (four simulated unequal-mass binaries in Table~\ref{tab:live_benchmarks}; full injected parameters and software versions in Extended Data Table~\ref{tab:ext_controls_cal}) keep the trained Stage~1--3 neural network weights of \heron{} (\textsc{YOLO26n}, \textsc{FlowHet}, and \textsc{UCBFlow})\cite{Sasli2026HeronPRD} fixed without retraining. Each one-month simulated LISA TDI $(A, E)$ stream ($\Tobs = 30.44\,\mathrm{d}$, $\Delta f = 3.803\times 10^{-7}\,\mathrm{Hz}$) combines stationary instrumental noise, unresolved Galactic confusion $S_c(f)$, $30$ bright resolved Galactic UCBs across $0.1\text{--}4.0\,\mathrm{mHz}$, and a time-truncated six-mode \phenomhm{} signal with harmonic content $(\ell,m) = (2,2)$, $(3,3)$, $(4,4)$, $(2,1)$, $(3,2)$, and $(4,3)$\cite{London2018PhenomHM} generated with \bbhx{}\cite{Katz2020BBHx} ($t \in [0, \Tobs]$, $t_c = \Tobs + \tpre$). E3 at $24\,\mathrm{h}$ and $6\,\mathrm{h}$ share the same random noise and UCB foreground seed evaluated on their respective shifted one-month slices.

Each contaminated stream is processed blindly through: (1) tiled \textsc{YOLO26n} spectrogram detection; (2) blind notched GPU matched filtering and wide-$q$ heterodyned normalizing-flow alerting on the unsubtracted stream; (3) \textsc{UCBFlow} frequency localization and rank-4 SVD $\mathcal{F}$-statistic subtraction; and (4) paired 11-dimensional Bayesian parameter estimation on the identical foreground-cleaned stream under both \phenomd{} and \phenomhm{}. To prevent rank-4 UCB projection from eroding loud multi-harmonic MBHB signals or truncation cliffs, Stage~3 temporarily subtracts a blind six-harmonic trial template fitted on UCB-notched bins ($\pm 20$ bins around detected UCB centres), skips windows straddling sharp trial-template cutoff steps, runs linear UCB subtraction, and restores the trial template. Auditing this step on E3 ($6\,\mathrm{h}$) confirms that unprotected subtraction erodes $4.52\%$ of the MBHB $\mathrm{SNR}^2$ ($\|P h\|^2 = 16{,}860$, leaving $82$ in-band outlier bins with excess $\chi^2 = 17{,}015$ in $9.5\,\mathrm{s}$), whereas protected subtraction eliminates all in-band outliers ($0$ bins, $\chi^2=0$, matched SNR $611.7$ vs.\ optimal $610.7$) for $22.3\,\mathrm{s}$ total runtime.

Stage~4 samples natively in standard mass ratio $q = m_2/m_1 \in [0.1, 1.0]$ and LISA constellation-frame coordinates $(t_L, \sin\beta_L, \lambda_L, \psi_L)$ via parallel-tempered MCMC (\eryn{}\cite{Karnesis2023eryn}, $36$ walkers, $5$ temperatures) with exact SSB Jacobian $|\mathrm{d}t_{\mathrm{SSB}}/\mathrm{d}t_L|$, differential-evolution and Fisher proposals, and volume-preserving eight-mode sky-hopping moves at fixed $\phi_0$:
\begin{equation}
  (\cos\iota,\; \sin\beta_L,\; \lambda_L,\; \psi_L)
  \;\longrightarrow\;
  \bigl(s\cos\iota,\; s\sin\beta_L,\; (\lambda_L + k\pi/2)\bmod 2\pi,\; (s\psi_L + k\pi/2)\bmod \pi\bigr),
  \label{eq:c4c2}
\end{equation}
with $s \in \{+1, -1\}$ and $k \in \{0, 1, 2, 3\}$. Equation~\eqref{eq:c4c2} forms the abelian group $C_4 \times C_2$ and is an exact symmetry of all aligned-spin harmonics simultaneously in the frozen long-wavelength limit; at high SNR, finite-arm-length and orbital-motion response asymmetries across $m>2$ modes break this degeneracy and isolate the true sky mode. Walkers are initialized blindly via a Fibonacci sky scan and damped Gauss--Newton optimization whose finite-difference Jacobians mask discrete \bbhx{} cutoff bins on $(\Mc, q, \chi_1, \chi_2, t_L)$. Auditing this masking on E3 ($6\,\mathrm{h}$) and E4 ($1\,\mathrm{h}$) across $0.5\times$--$2\times$ step multipliers verifies $<0.1\%$ variation in Fisher $A_{90}$ while suppressing a $350\times$ condition-number blowup on unmasked E4 ($\kappa = 4.0\times 10^{15}$ masked vs.\ $1.4\times 10^{18}$ unmasked).

To separate waveform-mismatch bias from intrinsic higher-mode statistical precision, we construct well-specified $(2,2)$-on-$(2,2)$ controls on E1 ($24\,\mathrm{h}$), E3 ($6\,\mathrm{h}$), and E4 ($1\,\mathrm{h}$) by replacing $h_{\mathrm{HM}}$ with $h_{22}$ on the identical foreground-cleaned data streams (holding instrumental noise, confusion, and UCB residuals fixed) and running duplicate independent restarts, alongside an extended $2{,}500$-step restart of mismatched E4 $(2,2)$-on-HM and four additional well-specified paired $(2,2)$ and HM runs at $\rho \in [35, 146]$ and $q = 0.85$ (Extended Data Table~\ref{tab:ext_controls_cal}).

\subsection*{Cosmology, 3D volumes, weak lensing, photo-$z$, and Fisher calibration}
Distances and comoving volumes adopt a flat Planck~2018 $\Lambda$CDM cosmology\cite{Planck2018}, with ecliptic-to-equatorial ICRS and Galactic rotations in \texttt{astropy}. Canonical 2D sky areas $(A_{50}, A_{90})$ use a Gaussian-smoothed ($\sigma=1$ cell) $720\times 360$ equal-area $(\lambda, \sin\beta)$ grid matching ref.~\cite{Sasli2026HeronPRD}; to audit smoothing inflation on compact posteriors, we also evaluate unsmoothed $1440\times 720$ grids and raw \textsc{HEALPix}\cite{Gorski2005} maps at $\mathrm{NSIDE}=128, 256, 512$ (Extended Data Table~\ref{tab:ext_host_counts}), confirming that smoothing accounts for the excess of E4's canonical area ($5.73\,\degsq$) over its unsmoothed area ($1.71\,\degsq$) and Fisher ellipse ($1.34\,\degsq$). Three-dimensional highest-posterior-density (HPD) comoving volumes $(V_{50}, V_{90})$ follow the density-ranking convention of Singer et al.\cite{Singer2016}:
\begin{equation}
  \Delta V_{jk} = \Delta\Omega_j\,\frac{V_c(z_{k+1}) - V_c(z_k)}{4\pi},
  \qquad
  \rho_{jk} = \frac{P_{jk}}{\Delta V_{jk}},
  \qquad
  V_p = \sum_{(j,k) \in \mathcal{H}_p} \Delta V_{jk},
  \label{eq:v3d}
\end{equation}
discretized across $64$ redshift shells (verified to $<0.6\%$ across $32, 64, 128$ shells and cross-checked against a non-parametric 3D \textsc{HEALPix}$\times z$ sample estimator).

Cosmological weak gravitational lensing adds irreducible fractional luminosity-distance dispersion\cite{Hirata2010, Cusin2021},
\begin{equation}
  \frac{\sigma_{\mathrm{lens}}(z)}{D_L} = 0.066\left[\frac{1 - (1+z)^{-0.25}}{0.25}\right]^{1.8},
  \label{eq:lensing}
\end{equation}
which we convolve directly into every Stage-4 MCMC posterior (averaging ten single-draw realizations at fixed sample size $N$) and every synthetic population binary. We also test $0.73\times$ galaxy-shear delensing\cite{Shapiro2010} and $1\text{--}5\%$ $H_0$ calibration uncertainty (for E3 at $6\,\mathrm{h}$, $V_{90}$ increases from $1.13\times 10^6\,\mathrm{Mpc}^3$ GW-only to $2.24\times 10^6$ delensed, $2.89\times 10^6$ undelensed, and $3.65\times 10^6$ with $1\%$ $H_0$ scatter, keeping $N_{\mathrm{FP,conf}} \le 0.056$). Photometric-redshift host filtering is audited under $\sigma_z/(1+z) \in \{0.02, 0.05\}$ with $5\%$ catastrophic outliers (reporting both host completeness and contaminant counts at $95\%$ gates), alongside full 2D sky-cone ($z \in [0.05, 5.0]$) spectroscopic vetting counts (Extended Data Table~\ref{tab:ext_host_counts}).

For the $100$-orientation mass--redshift map (Fig.~\ref{fig:goldilocks}) and $N=10{,}000$/channel population synthesis (Fig.~\ref{fig:yields}), we evaluate cutoff-masked 11-parameter GPU Fisher matrices $\Gamma_{ij} = 4\,\Delta f\,\mathrm{Re}\langle\partial_i h \mid \partial_j h\rangle$ in batched cuBLAS precision (verified to $<10^{-6}$ against scalar evaluation). Across all nine converged well-specified HM Bayesian runs ($\rho \in [35.8, 1551.7]$), median MCMC-to-Fisher ratios are $0.585\times$ in $A_{90}$ and $0.239\times$ in $V_{90}$, rising to $1.86\times$ at bimodal low SNR ($\rho = 35.8$). To guarantee that calibration factors never manufacture artificial higher-mode gains, we report full yields under symmetric unit multipliers ($m_A = m_V = 1$), symmetric SNR-tiered floors, and empirically calibrated multipliers with weak lensing (Extended Data Tables~\ref{tab:ext_pop_joint} and~\ref{tab:ext_controls_cal}).

\subsection*{Survey geometry, tiling union, and slew-limited NewAthena sensitivity}
Facility footprints, fields of view, depths, overheads, and duty cycles follow published designs for Rubin\cite{Ivezic2019, Andreoni2022}, Argus\cite{Law2022argus}, and NewAthena WFI\cite{Piro2023} (Extended Data Table~\ref{tab:ext_setup}; $|b| \ge 10^\circ$). Greedy circular-FoV tiling on equatorial \textsc{HEALPix} ($\mathrm{NSIDE}=128$) maps determines pointing counts; for E3 ($6\,\mathrm{h}$, HM), the four selected tiles span a spherical union of $33.4\,\degsq$ (accounting for tile overlap on $\mathrm{NSIDE}=512$), enclose $90\%$ of visible probability under inclusive $\mathrm{NSIDE}=128$ discs ($83.6\%$ under strict point-in-circle distance $\le 1.748^\circ$), and place the injected host $1.35^\circ$ from the third tile centre. For NewAthena, $\tpre$ denotes time remaining from the end of the LISA data slice to merger; pre-merger X-ray detection enforces a strict per-field on-source budget $T_{\mathrm{avail}} = (\tpre - 4\,\mathrm{h} - t_{\mathrm{lat}})/N_{\mathrm{tiles}} \ge 0.5\,\mathrm{h}$ with $N_{\mathrm{tiles}} \le 3$ and sensitivity
\begin{equation}
  F_{\mathrm{lim}}(T_{\mathrm{avail}}) = 1.0\times 10^{-16}\left(\frac{50\,\mathrm{ks}}{T_{\mathrm{avail}}}\right)^{\gamma}\,\mathrm{erg\,s^{-1}\,cm^{-2}},
  \label{eq:athena_slew}
\end{equation}
adopting $\gamma = 0.50$ (background-limited) as baseline and auditing $\gamma = 0.74$ (photon-limited\cite{Piro2023}) and alert-downlink latencies $t_{\mathrm{lat}} \in \{0, 1, 2, 4\}\,\mathrm{h}$ (Extended Data Table~\ref{tab:ext_pop_joint}).

\subsection*{Circumbinary-disk emission, $10^6$-quasar DRW suite, and causal Stage~I}
Bolometric luminosities $L_{\mathrm{bol}} = \fedd\,L_{\mathrm{Edd}}(\Msrc)$ map to AB magnitudes and soft X-ray flux via luminosity-dependent bolometric corrections\cite{Shen2020, Duras2020}, optical slope $\alpha_\nu = -0.44$\cite{VandenBerk2001}, and cosecant Galactic dust extinction ($A_r = 0.057/\sin|b|$ mag, accounting for the $3.0\%$ AGN-density difference between E3 at $|b|=48.1^\circ$ and E4 at $|b|=41.1^\circ$). The exact implemented fractional optical flux modulation is
\begin{equation}
  \frac{\Delta F(t)}{F_0} = (1 - f_{\mathrm{host}})
  \begin{cases}
    \begin{aligned}
      &f_{\mathrm{mini}}\!\left[\mathcal{D}(t)^{3-\alpha_\nu} - 1\right]
      + A_{\mathrm{cbd}}\,g_q\,E_{\mathrm{dec}}(a) \\
      &\quad\times\bigl[0.65\cos(\Phi_{\mathrm{cbd}}+0.4) + 0.35\cos(0.2\Phi_{\mathrm{cbd}}-0.8)\bigr],
    \end{aligned} & t < t_c, \\[12pt]
    -\delta_{\mathrm{dim}}\!\left[1 - \exp\!\left(-\dfrac{t - t_c}{t_{\mathrm{th}}}\right)\right], & t \ge t_c,
  \end{cases}
  \label{eq:lightcurve}
\end{equation}
where $\Phi_{\mathrm{orb}}(t) = -[\tau_{\mathrm{obs}}/(5\mathcal{M}_{c,\mathrm{det}})]^{5/8} + \phi_0$ depends strictly on the LISA-measured detector-frame chirp mass $\mathcal{M}_{c,\mathrm{det}} = (1+z)\mathcal{M}_{c,\mathrm{src}}$ (redshift cancels identically), $\mathcal{D}(t) = [\gamma_2(1 - \beta_2\sin\iota\cos\Phi_{\mathrm{orb}})]^{-1}$ with $\beta_2 = v_{\mathrm{orb}}/[(1+q)c]$, $g_q = \mathrm{clip}(q/0.3, 0.25, 1)$, $E_{\mathrm{dec}}(a) = \{1 + \exp[-(a/r_g - 12)/3]\}^{-1}$, $t_{\mathrm{th}} = \max[(1+z)\,2\pi(15)^{3/2} G\Msrc/(\alpha_{\mathrm{disk}} c^3), 4\,\mathrm{h}]$ ($\alpha_{\mathrm{disk}}=0.1$), and $f_{\mathrm{host}}$ is unvarying host-galaxy starlight dilution.

We simulate $N_{\mathrm{bg}} = 10^6$ Ornstein--Uhlenbeck DRW and flaring background quasars\cite{MacLeod2010, Graham2017} alongside $5{,}000$ isotropically inclined ($\cos\iota \sim \mathcal{U}(-0.98, 0.98)$) binaries in host DRW noise, applying exact $1\,\mathrm{h}$ boxcar flux integration across Argus stacks (which attenuates E3's pre-merger orbital RMS to $0.81\times$, $0.75\times$, and $0.60\times$ on nights $-3$, $-2$, and $-1$, and E4's from $0.94\times$ to $0.87\times$). We additionally audit separate Rubin-only ($30\,\mathrm{s}$ and deep $180\,\mathrm{s}$) and Argus-only cadences, a Burke et al.\cite{Burke2021} mass-scaled short-$\tau_{\mathrm{DRW}}$ background ($5\times 10^5$ nulls), a $17$-point physical emission sensitivity grid over $(f_{\mathrm{mini}}, \alpha_\nu, \phi_{\mathrm{cbd}}, t_{\mathrm{th}}, \delta_{\mathrm{dim}}, f_{\mathrm{host}})$, and strictly causal sequential Stage-I scoring at $\tpre = 24\,\mathrm{h}$ (archival Argus only), $6\,\mathrm{h}$ (Argus plus $24\,\mathrm{h}$-triggered Rubin), and $1\,\mathrm{h}$ with family-wise union false-alarm rates (Extended Data Table~\ref{tab:ext_drw}). Volumetric non-AGN transient contamination inside E3's $V_{90}$ over a $10\,\mathrm{d}$ window is bounded below $10^{-3}$ nuclear post-chirp supernovae and $<0.01$ tidal disruption events. Expected AGN counts integrate the Hopkins et al.\cite{Hopkins2007} luminosity function voxel-by-voxel (agreeing with $z_{\mathrm{mid}}$ evaluation to $0.04\%$) and are cross-checked against Shen et al.\cite{Shen2020} Global Fit~A ($1.62\text{--}1.80\times$ higher counts; Extended Data Tables~\ref{tab:ext_host_counts} and~\ref{tab:ext_controls_cal}).

\subsection*{Astrophysical population synthesis and reverse-search sensitivity}
We simulate $N=10{,}000$ binaries per channel across \texttt{PopIII}, \texttt{Q3-d}, and \texttt{Q3-nod}\cite{Barausse2012, Klein2016, Mangiagli2022} (Extended Data Table~\ref{tab:ext_pop_joint}; our \texttt{PopIII} normalization of $45\,\mathrm{yr}^{-1}$ represents the subset within $\Msrc \in [10^{4.5}, 10^{7.3}]\,\Msun$ and $z \in [0.15, 6.5]$ out of Klein et al.'s\cite{Klein2016} $175.36\,\mathrm{yr}^{-1}$ all-redshift total, while \texttt{Q3-d} and \texttt{Q3-nod} lie nearly wholly within this window). Every binary is evaluated identically under $(2,2)$ and HM at $\tpre = 24$, $6$, and $1\,\mathrm{h}$ and post-merger ($t_c = \Tobs - 0.5\,\mathrm{h}$), including fair $(2,2)$ Argus coverage and exact event-level independent duty-cycle unions $p_{\mathrm{any},i} = 1 - \prod_{f \in \{R,A,X\}}(1 - d_f \mathbb{I}_{f,i})$ (where $d_X = 0.50$ is NewAthena's solar field of regard). Stage~II evaluates $N_{\mathrm{FP,conf}}$ inside $\min(V_{90,\mathrm{pre}}, V_{90,\mathrm{post}})$ (with pre-merger-$V_{90}$ and purity-weighted $\sum p_{\mathrm{cov}}\,e^{-N_{\mathrm{FP}}}$ variants in Extended Data Table~\ref{tab:ext_controls_cal}). Epistemic Monte Carlo standard errors on expected four-year rates are separated cleanly from aleatory Poisson mission-count intervals, and paired bootstrap resampling ($2{,}000$ draws) provides $95\%$ confidence intervals on HM/$(2,2)$ yield ratios.

For reverse-search sensitivity (Extended Data Fig.~\ref{fig:ext_joint}), optical chirp priors motivate reducing the effective LISA search trial space\cite{Ashton2018}. Rather than relying on an uncalibrated full-population prior odds model, we evaluate illustrative frequentist $\chi^2_4(\rho_{\mathrm{GW}}^2)$ detection efficiencies at nominal $\mathrm{FAP} = 10^{-3}$ across effective trial counts listed in Extended Data Table~\ref{tab:ext_pop_joint}, comparing joint GW+EM alerts ($\rho_{\mathrm{thr}}=7.3$) against both canonical ($\rho_{\mathrm{thr}}=12.0$, advancing alerts by $1.4\text{--}15.6\,\mathrm{h}$) and idealized Gaussian ($\rho_{\mathrm{thr}}=8.7$, advancing alerts by $0.5\text{--}5.9\,\mathrm{h}$) blind references. For Galactic double white dwarfs (DWDs), $400$ randomly oriented \textsc{gbgpu}\cite{Cornish2007, Katz2022GBGPU} waveforms ($f_{\mathrm{GW}}=2.8\,\mathrm{mHz}$) projected onto \heron{} Stage~3's rank-4 SVD basis ($\langle 2\mathcal{F}_4 \rangle = 4.006$ over $20{,}000$ noise trials, $100.0\%$ $\mathrm{SNR}^2$ capture) are integrated over an exponential thin disk\cite{Korol2017} for blind horizons of $3.0\,\mathrm{kpc}$ ($1\,\mathrm{yr}$), $5.0\,\mathrm{kpc}$ ($4\,\mathrm{yr}$ confusion-adjusted), and $6.0\,\mathrm{kpc}$ ($4\,\mathrm{yr}$ $\sqrt{T}$ scaling), yielding $2.4\text{--}6.2\times$ geometric gravitational-wave horizon upper bounds prior to optical magnitude and Galactic-plane extinction limits (for detached $M_{\mathrm{abs}}\approx 11$ WDs at $A_r=0.5$, Rubin reaches $\sim 4\,\mathrm{kpc}$ and Argus $\sim 1.8\,\mathrm{kpc}$).

\subsection*{Data availability}
The base simulated LISA data generator is part of the publicly available \heron{} repository. All derived multi-messenger catalogues, $100$-orientation localization grids, $10^6$-quasar DRW outputs, $10{,}000$-binary population catalogues per formation channel, and Stage-4 posterior products supporting the figures and tables of this study will be released publicly upon publication and are available from the corresponding author upon reasonable request.

\subsection*{Code availability}
The base four-stage \heron{} pre-merger gravitational-wave pipeline is publicly available at \url{https://github.com/asasli/HERON}. The multi-messenger cosmology, weak-lensing, circumbinary-disk, DRW injection--recovery, survey-tiling, and six-harmonic \phenomhm{} analysis scripts developed for this work will be released publicly in a companion repository upon publication.

\section*{Acknowledgements}
A.S.\ and M.W.C.\ acknowledge support from Schmidt Sciences through the Schmidt Observatory System Broker project at the University of Minnesota. A.S.\ and M.W.C.\ acknowledge support from the National Science Foundation under grant numbers PHY-2308862 and PHY-2117997. A.S., M.W.C., and V.M.\ acknowledge support from the Norwegian Centennial Chair Program (NOCC) through a transatlantic mini-grant award. A.S., M.W.C., and M.L.K.\ acknowledge support from NASA under grant number 24-LPS24-0009. N.K.\ was supported by the Hellenic Foundation for Research and Innovation (H.F.R.I.) under the 4th Call for HFRI Research Projects to support Post-doctoral Researchers (Project No.~28418). N.S.\ and N.K.\ acknowledge support from the Gr-PRODEX 2019 funding program (PEA 4000132310). N.S.\ acknowledges funding from H.F.R.I.\ Project No.~26254. B.M.\ and K.E.S.F.\ are supported by NSF AST-2206096, AST-1831415, and Simons Foundation Grant 533845. This publication is part of a project that has received funding from the European Union's Horizon Europe Research and Innovation Programme under Grant Agreement No.~101131928. We acknowledge the computational resources provided by the Minnesota Supercomputing Institute (MSI) at the University of Minnesota.

\section*{Author contributions}
A.S.\ designed the multi-messenger study, extended Stage~4 to six-harmonic \phenomhm{}, developed the Rubin, Argus, and NewAthena survey, DRW injection--recovery, and population framework, carried out the simulations, and drafted the manuscript. M.W.C.\ contributed to the multi-messenger observing strategy. N.K.\ and M.L.K.\ contributed to the Bayesian inference architecture, waveform implementation, and statistical validation. K.E.S.F.\ and B.M.\ contributed the accreting circumbinary-disk and AGN precursor astrophysics. V.M.\ and N.S.\ contributed to manuscript revision. All authors reviewed and approved the final manuscript.

\section*{Competing interests}
The authors declare no competing interests.

\bibliographystyle{unsrtnat}
\bibliography{refs}

@article{Sasli2026HeronPRD,
  author = {Sasli, A. and Karnesis, N. and Katz, M. L. and Karamanis, M. and Ford, K. E. S. and McKernan, B. and Coughlin, M. W. and Mandic, V. and Stergioulas, N.},
  title = {{LISA} as a continuous early-warning instrument for massive black-hole binary mergers},
  journal = {arXiv e-prints},
  year = {2026},
  note = {arXiv:2612.25668}
}

@article{LISA2017,
  author = {Amaro-Seoane, P. and others},
  title = {Laser Interferometer Space Antenna},
  journal = {arXiv e-prints},
  year = {2017},
  note = {arXiv:1702.00786}
}

@article{Colpi2024LISA,
  author = {Colpi, M. and others},
  title = {{LISA} Definition Study Report},
  journal = {arXiv e-prints},
  year = {2024},
  note = {arXiv:2402.07571}
}

@article{Klein2016,
  author = {Klein, A. and others},
  title = {Science with the space-based interferometer {eLISA}: Supermassive black hole binaries},
  journal = {Phys. Rev. D},
  volume = {93},
  pages = {024003},
  year = {2016}
}

@article{Barausse2020,
  author = {Barausse, E. and others},
  title = {Prospects for fundamental physics with {LISA}},
  journal = {Gen. Relativ. Gravit.},
  volume = {52},
  pages = {81},
  year = {2020}
}

@article{Tamanini2016,
  author = {Tamanini, N. and others},
  title = {Science with the space-based interferometer {eLISA}. {III}: Probing the expansion of the {Universe} using gravitational wave standard sirens},
  journal = {J. Cosmol. Astropart. Phys.},
  volume = {2016},
  pages = {002},
  year = {2016}
}

@article{Mangiagli2020,
  author = {Mangiagli, A. and Klein, A. and Bonetti, M. and Katz, M. L. and Sesana, A. and Volonteri, M. and Colpi, M. and Marsat, S. and Babak, S.},
  title = {Observing the inspiral of coalescing massive black hole binaries with {LISA} in the era of multimessenger astrophysics},
  journal = {Phys. Rev. D},
  volume = {102},
  pages = {084056},
  year = {2020}
}

@article{Mangiagli2022,
  author = {Mangiagli, A. and Caprini, C. and Volonteri, M. and Marsat, S. and Vergani, S. and Tamanini, N. and Inchausp\'e, H.},
  title = {Massive black hole binaries in {LISA}: multimessenger prospects and electromagnetic counterparts},
  journal = {Phys. Rev. D},
  volume = {106},
  pages = {103017},
  year = {2022}
}

@article{Marsat2021,
  author = {Marsat, S. and Baker, J. G. and Dal Canton, T.},
  title = {Exploring the {Bayesian} parameter estimation of binary black holes with {LISA}},
  journal = {Phys. Rev. D},
  volume = {103},
  pages = {083011},
  year = {2021}
}

@article{Ivezic2019,
  author = {Ivezi\'c, \v{Z}. and others},
  title = {{LSST}: From science drivers to reference design and anticipated data products},
  journal = {Astrophys. J.},
  volume = {873},
  pages = {111},
  year = {2019}
}

@article{Andreoni2022,
  author = {Andreoni, I. and others},
  title = {Target-of-opportunity observations of gravitational-wave events with {Vera C. Rubin Observatory}},
  journal = {Astrophys. J. Suppl. Ser.},
  volume = {260},
  pages = {18},
  year = {2022}
}

@article{Law2022argus,
  author = {Law, N. M. and others},
  title = {Low-cost access to the deep, high-cadence sky: the {Argus Optical Array}},
  journal = {Publ. Astron. Soc. Pac.},
  volume = {134},
  pages = {035003},
  year = {2022}
}

@article{Piro2023,
  author = {Piro, L. and others},
  title = {Chasing supermassive black hole merging events with {Athena} and {LISA}},
  journal = {Mon. Not. R. Astron. Soc.},
  volume = {521},
  pages = {2577},
  year = {2023}
}

@article{Bogdanovic2022,
  author = {Bogdanovi\'c, T. and Miller, M. C. and Blecha, L.},
  title = {Electromagnetic counterparts to massive black-hole mergers},
  journal = {Living Rev. Relativ.},
  volume = {25},
  pages = {3},
  year = {2022}
}

@article{DOrazio2015,
  author = {D'Orazio, D. J. and Haiman, Z. and Schiminovich, D.},
  title = {Relativistic boost as the cause of periodicity in a massive black-hole binary candidate},
  journal = {Nature},
  volume = {525},
  pages = {351--353},
  year = {2015}
}

@article{Bowen2017,
  author = {Bowen, D. B. and Campanelli, M. and Krolik, J. H. and Mewes, V. and Noble, S. C.},
  title = {Relativistic dynamics and mass exchange in binary black hole mini-disks},
  journal = {Astrophys. J.},
  volume = {838},
  pages = {42},
  year = {2017}
}

@article{Duffell2020,
  author = {Duffell, P. C. and D'Orazio, D. and Derdzinski, A. and Haiman, Z. and MacFadyen, A. and Rosen, A. L. and Zrake, J.},
  title = {Circumbinary disks: accretion and torque as a function of mass ratio and disk viscosity},
  journal = {Astrophys. J.},
  volume = {901},
  pages = {25},
  year = {2020}
}

@article{Avara2024,
  author = {Avara, M. J. and Krolik, J. H. and Campanelli, M. and Noble, S. C. and Bowen, D. and Ryu, T.},
  title = {Accretion onto a supermassive black hole binary before merger},
  journal = {Astrophys. J.},
  volume = {974},
  pages = {242},
  year = {2024}
}

@article{Tiwari2025,
  author = {Tiwari, V. and Chan, C.-H. and Bogdanovi\'c, T. and Jiang, Y.-F. and Davis, S. W. and Ferrel, S.},
  title = {Radiation magnetohydrodynamic simulation of sub-{Eddington} circumbinary disk around an equal-mass massive black hole binary},
  journal = {Astrophys. J.},
  volume = {986},
  pages = {158},
  year = {2025}
}

@article{MacLeod2010,
  author = {MacLeod, C. L. and others},
  title = {Modeling the time variability of {SDSS Stripe 82} quasars as a damped random walk},
  journal = {Astrophys. J.},
  volume = {721},
  pages = {1014--1033},
  year = {2010}
}

@article{Kelly2009,
  author = {Kelly, B. C. and Bechtold, J. and Siemiginowska, A.},
  title = {Are the variations in quasar optical flux driven by thermal fluctuations?},
  journal = {Astrophys. J.},
  volume = {698},
  pages = {895--910},
  year = {2009}
}

@article{ONeill2009,
  author = {O'Neill, S. M. and Miller, M. C. and Bogdanovi\'c, T. and Reynolds, C. S. and Schnittman, J. D.},
  title = {Reaction of accretion disks to abrupt mass loss during binary black hole merger},
  journal = {Astrophys. J.},
  volume = {700},
  pages = {859--871},
  year = {2009}
}

@article{Hopkins2007,
  author = {Hopkins, P. F. and Richards, G. T. and Hernquist, L.},
  title = {An observational determination of the bolometric quasar luminosity function},
  journal = {Astrophys. J.},
  volume = {654},
  pages = {731--753},
  year = {2007}
}

@article{Shen2020,
  author = {Shen, X. and Hopkins, P. F. and Faucher-Gigu\`ere, C.-A. and Alexander, D. M. and Richards, G. T. and Ross, N. P. and Hickox, R. C.},
  title = {The bolometric quasar luminosity function at $z = 0$--$7$},
  journal = {Mon. Not. R. Astron. Soc.},
  volume = {495},
  pages = {3252--3275},
  year = {2020}
}

@article{Duras2020,
  author = {Duras, F. and others},
  title = {Universal bolometric corrections for active galactic nuclei over seven luminosity decades},
  journal = {Astron. Astrophys.},
  volume = {636},
  pages = {A73},
  year = {2020}
}

@article{Graham2017,
  author = {Graham, M. J. and others},
  title = {Understanding extreme quasar optical variability with {CRTS} -- {I}. {Major} {AGN} flares},
  journal = {Mon. Not. R. Astron. Soc.},
  volume = {470},
  pages = {4112--4132},
  year = {2017}
}

@article{Katz2020BBHx,
  author = {Katz, M. L. and Marsat, S. and Chua, A. J. K. and Babak, S. and Larson, S. L.},
  title = {{GPU}-accelerated massive black hole binary parameter estimation with {LISA}},
  journal = {Phys. Rev. D},
  volume = {102},
  pages = {023033},
  year = {2020}
}

@article{London2018PhenomHM,
  author = {London, L. and Khan, S. and Fauchon-Jones, E. and Garc\'ia, C. and Hannam, M. and Husa, S. and Jim\'enez-Forteza, X. and Kalaghatgi, C. and Ohme, F. and Pannarale, F.},
  title = {First higher-multipole model of gravitational waves from spinning and coalescing black-hole binaries},
  journal = {Phys. Rev. Lett.},
  volume = {120},
  pages = {161102},
  year = {2018}
}

@article{Littenberg2023glass,
  author = {Littenberg, T. B. and Cornish, N. J.},
  title = {Prototype global analysis of {LISA} data with multiple source types},
  journal = {Phys. Rev. D},
  volume = {107},
  pages = {063004},
  year = {2023}
}

@article{Katz2024,
  author = {Katz, M. L. and Karnesis, N. and Korsakova, N. and Gair, J. R. and Stergioulas, N.},
  title = {Efficient {GPU}-accelerated multisource global fit pipeline for {LISA} data analysis},
  journal = {Phys. Rev. D},
  volume = {111},
  pages = {024060},
  year = {2025}
}

@article{Karnesis2023eryn,
  author = {Karnesis, N. and Katz, M. L. and Korsakova, N. and Gair, J. R. and Stergioulas, N.},
  title = {Eryn: a multipurpose sampler for {Bayesian} inference},
  journal = {Mon. Not. R. Astron. Soc.},
  volume = {526},
  pages = {4814--4830},
  year = {2023}
}

@article{Planck2018,
  author = {{Planck Collaboration}},
  title = {Planck 2018 results. {VI}. {Cosmological} parameters},
  journal = {Astron. Astrophys.},
  volume = {641},
  pages = {A6},
  year = {2020}
}

@article{Kocsis2008,
  author = {Kocsis, B. and Haiman, Z. and Menou, K.},
  title = {Premerger localization of gravitational-wave standard sirens with {LISA}: triggered search for an electromagnetic counterpart},
  journal = {Astrophys. J.},
  volume = {684},
  pages = {870--887},
  year = {2008}
}

@article{VandenBerk2001,
  author = {Vanden Berk, D. E. and others},
  title = {Composite quasar spectra from the {Sloan Digital Sky Survey}},
  journal = {Astron. J.},
  volume = {122},
  pages = {549--564},
  year = {2001}
}

@article{Barausse2012,
  author = {Barausse, E.},
  title = {The evolution of massive black holes and their spins in their galactic hosts},
  journal = {Mon. Not. R. Astron. Soc.},
  volume = {423},
  pages = {2533--2557},
  year = {2012}
}

@article{Haiman2017,
  author = {Haiman, Z.},
  title = {Electromagnetic chirp of a compact binary black hole: a phase template for the gravitational wave inspiral},
  journal = {Phys. Rev. D},
  volume = {96},
  pages = {023004},
  year = {2017}
}

@article{DalCanton2019,
  author = {Dal Canton, T. and Mangiagli, A. and Noble, S. C. and Schnittman, J. and Ptak, A. and Klein, A. and Sesana, A. and Camp, J.},
  title = {Detectability of modulated {X}-rays from {LISA}'s supermassive black hole mergers},
  journal = {Astrophys. J.},
  volume = {886},
  pages = {146},
  year = {2019}
}

@article{Porter2008,
  author = {Porter, E. K. and Cornish, N. J.},
  title = {The effect of higher harmonic corrections on the detection of massive black hole binaries with {LISA}},
  journal = {Phys. Rev. D},
  volume = {78},
  pages = {064005},
  year = {2008}
}

@article{Gorski2005,
  author = {G\'orski, K. M. and Hivon, E. and Banday, A. J. and Wandelt, B. D. and Hansen, F. K. and Reinecke, M. and Bartelmann, M.},
  title = {{HEALPix}: a framework for high-resolution discretization and fast analysis of data distributed on the sphere},
  journal = {Astrophys. J.},
  volume = {622},
  pages = {759--771},
  year = {2005}
}

@article{Tiede2024,
  author = {Tiede, C. and D'Orazio, D. J. and Zwick, L. and Duffell, P. C.},
  title = {Disk-induced binary precession: implications for dynamics and multimessenger observations of black hole binaries},
  journal = {Astrophys. J.},
  volume = {964},
  pages = {46},
  year = {2024}
}

@article{Tiede2022,
  author = {Tiede, C. and Zrake, J. and MacFadyen, A. and Haiman, Z.},
  title = {How binaries accrete: hydrodynamic simulations with passive tracer particles},
  journal = {Astrophys. J.},
  volume = {932},
  pages = {24},
  year = {2022}
}

@article{Ashton2018,
  author = {Ashton, G. and Burns, E. and Dal Canton, T. and Dent, T. and Eggenstein, H.-B. and Nielsen, A. B. and Prix, R. and Was, M. and Zhu, S. J.},
  title = {Coincident detection significance in multimessenger astronomy},
  journal = {Astrophys. J.},
  volume = {860},
  pages = {6},
  year = {2018}
}

@article{Korol2017,
  author = {Korol, V. and Rossi, E. M. and Groot, P. J. and Nelemans, G. and Toonen, S. and Brown, A. G. A.},
  title = {Prospects for detection of detached double white dwarf binaries with {Gaia}, {LSST} and {LISA}},
  journal = {Mon. Not. R. Astron. Soc.},
  volume = {470},
  pages = {1894--1910},
  year = {2017}
}

@article{Burdge2019,
  author = {Burdge, K. B. and others},
  title = {General relativistic orbital decay in a seven-minute-orbital-period eclipsing binary system},
  journal = {Nature},
  volume = {571},
  pages = {528--531},
  year = {2019}
}

@article{Kupfer2024,
  author = {Kupfer, T. and Korol, V. and Littenberg, T. B. and Shah, S. and Savalle, E. and Groot, P. J. and Marsh, T. R. and Le Jeune, M. and Nelemans, G. and Pala, A. F. and Petiteau, A. and Ramsay, G. and Steeghs, D. and Babak, S.},
  title = {{LISA} {Galactic} binaries with astrometry from {Gaia} {DR3}},
  journal = {Astrophys. J.},
  volume = {963},
  pages = {100},
  year = {2024}
}

@article{Katz2022GBGPU,
  author = {Katz, M. L. and Danielski, C. and Karnesis, N. and Korol, V. and Tamanini, N. and Cornish, N. J. and Littenberg, T. B.},
  title = {{Bayesian} characterization of circumbinary sub-stellar objects with {LISA}},
  journal = {Mon. Not. R. Astron. Soc.},
  volume = {517},
  pages = {697--711},
  year = {2022}
}

@article{Singer2016,
  author = {Singer, L. P. and others},
  title = {Going the distance: mapping host galaxies of {LIGO} and {Virgo} sources in three dimensions using local cosmography and targeted follow-up},
  journal = {Astrophys. J. Lett.},
  volume = {829},
  pages = {L15},
  year = {2016}
}

@article{Apostolatos1994,
  author = {Apostolatos, T. A. and Cutler, C. and Sussman, G. J. and Thorne, K. S.},
  title = {Spin-induced orbital precession and its modulation of the gravitational waveforms from merging binaries},
  journal = {Phys. Rev. D},
  volume = {49},
  pages = {6274--6297},
  year = {1994}
}

@article{Cornish2007,
  author = {Cornish, N. J. and Littenberg, T. B.},
  title = {Tests of {Bayesian} model selection techniques for gravitational wave astronomy},
  journal = {Phys. Rev. D},
  volume = {76},
  pages = {083006},
  year = {2007}
}

@article{Hirata2010,
  author = {Hirata, C. M. and Holz, D. E. and Cutler, C.},
  title = {Reducing the weak lensing noise for the gravitational wave {Hubble} diagram using the non-{Gaussianity} of the magnification distribution},
  journal = {Phys. Rev. D},
  volume = {81},
  pages = {124046},
  year = {2010}
}

@article{Cusin2021,
  author = {Cusin, G. and Tamanini, N.},
  title = {Characterization of lensing selection effects for {LISA} massive black hole binary mergers},
  journal = {Mon. Not. R. Astron. Soc.},
  volume = {504},
  pages = {3610--3618},
  year = {2021}
}

@article{Shapiro2010,
  author = {Shapiro, C. and Bacon, D. J. and Hendry, M. and Hoyle, B.},
  title = {Delensing gravitational wave standard sirens with shear and flexion maps},
  journal = {Mon. Not. R. Astron. Soc.},
  volume = {404},
  pages = {858--866},
  year = {2010}
}

@article{Burke2021,
  author = {Burke, C. J. and others},
  title = {A characteristic optical variability time scale in astrophysical accretion disks},
  journal = {Science},
  volume = {373},
  pages = {789--792},
  year = {2021}
}

@article{Shah2012,
  author = {Shah, S. and van der Sluys, M. and Nelemans, G.},
  title = {Using electromagnetic observations to aid gravitational-wave parameter estimation of compact binaries observed with {LISA}},
  journal = {Astron. Astrophys.},
  volume = {544},
  pages = {A153},
  year = {2012}
}

\clearpage
\renewcommand{\tablename}{Extended Data Table}
\setcounter{table}{0}

\begin{table}[!t]
\centering
\caption{\textbf{Host observables, smoothing audit, weak lensing, QLF comparison, photo-$z$, and 2D-cone vetting counts for simulated \heron{} benchmarks.} Apparent magnitudes assume $\fedd = 0.5$ and Galactic extinction at each sky position. Unsmoothed $A_{90}$ ($1440\times 720$) audits grid-smoothing effects; $V_{90,\mathrm{WL}}$ folds undelensed weak lensing\cite{Hirata2010, Cusin2021} directly into Stage-4 MCMC samples. $N_{\mathrm{AGN}}$ ($r<25.5$) compares Hopkins et al.\cite{Hopkins2007} (GW-only / WL) with Shen et al.\cite{Shen2020} Global Fit~A (GW-only); Stage~I/II contaminant counts use the $10^6$-quasar smeared isotropic DRW rates (Extended Data Table~\ref{tab:ext_drw}). Photo-$z$ column reports $N_{\mathrm{FP,conf}}$ (and host completeness) for a $95\%$ gate with $\sigma_z/(1+z)=0.02$ plus $5\%$ outliers; 2D-cone column gives Stage-I chirp candidates across $z\in[0.05,5]$ with zero prior redshifts.}
\label{tab:ext_host_counts}
\scriptsize
\setlength{\tabcolsep}{2.0pt}
\resizebox{\linewidth}{!}{%
\begin{tabular}{@{}lccccccccc@{}}
\toprule
Case ($\tpre$) & $m_r/m_g$ & Model & $A_{90,\mathrm{raw}}$ & $V_{90,\mathrm{WL}}$ & $N_{\mathrm{AGN}}$ (Hop. & $N_{\mathrm{AGN}}$ & $N_{\mathrm{FP,pre}}$ & $N_{\mathrm{FP,conf}}$ & Photo-$z$ S2 / \\
 & [AB] &  & [$\degsq$] & [$\mathrm{Mpc}^3$] & GW / WL) & (Shen) & (GW / WL) & (GW / WL) & 2D-cone S1 \\
\midrule
E1 ($24\,\mathrm{h}$) & $26.4/26.6$ & $(2,2)$ & $8.47$ & $4.10\times 10^7$ & $6{,}554 / 8{,}415$ & $11{,}532$ & $1.12 / 1.44$ & $0.24 / 0.30$ & $0.39$ ($80\%$) / $15.8$ \\
 & & HM & $8.95$ & $2.44\times 10^7$ & $3{,}697 / 5{,}108$ & $6{,}547$ & $\mathbf{0.63 / 0.87}$ & $\mathbf{0.13 / 0.18}$ & $\mathbf{0.27}$ ($83\%$) / $12.8$ \\[2pt]
E2 ($6\,\mathrm{h}$) & $25.1/25.3$ & $(2,2)$ & $15.5$ & $8.73\times 10^7$ & $21{,}951 / 23{,}419$ & $39{,}724$ & $3.75 / 4.01$ & $0.79 / 0.84$ & $1.12$ ($10\%$) / $51.4$ \\
 & & HM & $29.7$ & $5.47\times 10^7$ & $11{,}126 / 13{,}596$ & $20{,}113$ & $\mathbf{1.90 / 2.33}$ & $\mathbf{0.40 / 0.49}$ & $\mathbf{0.77}$ ($83\%$) / $35.7$ \\[2pt]
E3 ($24\,\mathrm{h}$) & $22.7/22.8$ & $(2,2)$ & $17.0$ & $1.89\times 10^7$ & $7{,}126 / 8{,}001$ & $11{,}484$ & $1.22 / 1.37$ & $0.26 / 0.29$ & $0.72$ ($91\%$) / $83.0$ \\
 & & HM & $53.2$ & $9.27\times 10^6$ & $2{,}817 / 3{,}932$ & $4{,}543$ & $\mathbf{0.48 / 0.67}$ & $\mathbf{0.10 / 0.14}$ & $\mathbf{0.55}$ ($90\%$) / $67.4$ \\[2pt]
E3 ($6\,\mathrm{h}$) & $22.7/22.8$ & $(2,2)$ & $17.7$ & $1.34\times 10^8$ & $43{,}786 / 46{,}983$ & $75{,}413$ & $7.49 / 8.03$ & $1.58 / 1.69$ & $2.92$ ($11\%$) / $268$ \\
 & & HM & $22.8$ & $2.89\times 10^6$ & $483 / 1{,}229$ & $780$ & $\mathbf{0.083 / 0.21}$ & $\mathbf{0.017 / 0.044}$ & $\mathbf{0.22}$ ($90\%$) / $27.4$ \\[2pt]
E4 ($1\,\mathrm{h}$) & $21.5/21.7$ & $(2,2)^\dagger$ & $50.3$ & $6.17\times 10^8$ & $2.12\times 10^5 / 2.13\times 10^5$ & $3.68\times 10^5$ & $860 / 861$ & $158 / 158$ & $199$ ($18\%$) / $1.49\times 10^4$ \\
 & & HM & $1.71$ & $5.51\times 10^5$ & $98.6 / 228$ & $160$ & $\mathbf{0.40 / 0.92}$ & $\mathbf{0.073 / 0.17}$ & $\mathbf{0.82}$ ($91\%$) / $114$ \\
\bottomrule
\end{tabular}%
}
\par\smallskip
\begin{minipage}{\linewidth}
\scriptsize\raggedright
$^\dagger$Diagnostic only (unconverged mismatched fit; Table~\ref{tab:live_benchmarks}). Unsmoothed $1440\times 720$ counts under-estimate diffuse $(2,2)$ arcs due to sparse pixel occupancy, whereas compact HM posteriors match \textsc{HEALPix} ($\mathrm{NSIDE}=256$: $9.39, 31.3, 57.2, 24.3, 1.84\,\degsq$). At $\sigma_z/(1+z)=0.05$, E3 ($6\,\mathrm{h}$, HM) has photo-$z$ $N_{\mathrm{FP,conf}}=0.55$ ($90\%$ completeness).
\end{minipage}
\end{table}

\begin{table}[!t]
\centering
\caption{\textbf{Empirical $10^6$-quasar DRW injection--recovery rates, facility cadences, physical emission sensitivity, and causal Stage-I scoring.} Panel~\textbf{a} reports fixed-threshold operating points ($S_{\mathrm{pre}} \ge 6.0$; Stage~II adds $S_{\mathrm{post}} \ge 3.5$) with exact $1\,\mathrm{h}$ Argus boxcar smearing and isotropic $\cos\iota \sim \mathcal{U}(-0.98,0.98)$, plus facility-separated and Burke et al.\cite{Burke2021} short-$\tau$ ablations ($95\%$ Clopper--Pearson CIs). Panel~\textbf{b} shows E3 physical optical-emission sensitivity ($N_{\mathrm{sig}}=2{,}000$ per variant). Panel~\textbf{c} shows strictly causal sequential Stage-I scoring using only photometry available before each alert epoch ($N_{\mathrm{bg}}=2\times 10^5$).}
\label{tab:ext_drw}
\scriptsize
\setlength{\tabcolsep}{3.0pt}
\renewcommand{\arraystretch}{1.10}

\resizebox{\linewidth}{!}{%
\begin{tabular}{@{}lccccc@{}}
\toprule
\textbf{a, DRW injection--recovery ($1\,\mathrm{h}$ smeared, isotropic)} & Stage & Hits ($k / N_{\mathrm{bg}}$) & Empirical FPR & $95\%$ CI & Signal TPR \\
\midrule
E3 Dual Argus+Rubin ($3\times 10^6\,\Msun$) & Stage~I & $171 / 10^6$ & $1.71\times 10^{-4}$ & $[1.46, 1.99]\times 10^{-4}$ & $96.7\%$ \\
 & Stage~II & $36 / 10^6$ & $3.60\times 10^{-5}$ & $[2.52, 4.98]\times 10^{-5}$ & $81.2\%$ \\
E3 Doppler-only ($A_{\mathrm{cbd}}=0$) & Stage~I / II & $171 / 36$ & $1.71\times 10^{-4} / 3.60\times 10^{-5}$ & as above & $91.6\% / 77.8\%$ \\
E4 Dual Argus+Rubin ($8\times 10^6\,\Msun$) & Stage~I & $4{,}053 / 10^6$ & $4.05\times 10^{-3}$ & $[3.93, 4.18]\times 10^{-3}$ & $100.0\%$ \\
 & Stage~II & $743 / 10^6$ & $7.43\times 10^{-4}$ & $[6.91, 7.98]\times 10^{-4}$ & $79.8\%$ \\
E3 Burke+2021 short-$\tau$ DRW & Stage~I / II & $202 / 45$ ($5\times 10^5$) & $4.04\times 10^{-4} / 9.00\times 10^{-5}$ & $[3.5,4.6]\times10^{-4} / [6.6,12]\times10^{-5}$ & $96.4\% / 79.0\%$ \\
E3 Rubin-only ($30\,\mathrm{s}$) & Stage~I / II & $61 / 13$ ($5\times 10^5$) & $1.22\times 10^{-4} / 2.60\times 10^{-5}$ & $[0.93,1.57]\times10^{-4} / [1.4,4.5]\times10^{-5}$ & $97.4\% / 84.6\%$ \\
E4 Argus-only ($1\,\mathrm{h}$, $g=21.7$) & Stage~I / II & $17 / 5$ ($5\times 10^5$) & $3.40\times 10^{-5} / 1.00\times 10^{-5}$ & $[2.0,5.4]\times10^{-5} / [0.3,2.3]\times10^{-5}$ & $2.3\% / 0.6\%$ \\
E2 Rubin-only deep ($180\,\mathrm{s}$, $r=25.1$) & Stage~I / II & $2 / 1$ ($2\times 10^5$) & $1.00\times 10^{-5} / 5.00\times 10^{-6}$ & $[0.12,3.6]\times10^{-5} / [0.01,2.8]\times10^{-5}$ & $14.8\% / 8.9\%$ \\
\end{tabular}%
}\par
\vspace{6pt}

\resizebox{\linewidth}{!}{%
\begin{tabular}{@{}lcclcc@{}}
\textbf{b, E3 physical emission grid} & S1 TPR & S2 TPR & \textbf{E3 variant (cont.)} & S1 TPR & S2 TPR \\
\midrule
Baseline ($f_{\mathrm{mini}}=0.30, \alpha_\nu=-0.44$) & $96.7\%$ & $83.4\%$ & Doppler-only ($f_{\mathrm{mini}}=0.10 / 0.05 / 0.01$) & $11.3 / 0.1 / 0.0\%$ & $10.4 / 0.1 / 0.0\%$ \\
Independent CBD phase $\phi_{\mathrm{cbd}}$ & $91.7\%$ & $78.6\%$ & Doppler-only Rayleigh--Jeans ($\alpha_\nu=+2$) & $2.6\%$ & $2.5\%$ \\
Rayleigh--Jeans ($\alpha_\nu=+2$) + CBD & $20.0\%$ & $17.9\%$ & Slower dimming ($t_{\mathrm{th}} = 2 / 5 / 15\,\mathrm{d}$) & $91.2 / 91.9 / 90.8\%$ & $66.3 / 23.3 / 2.4\%$ \\
Lower mod. ($f_{\mathrm{mini}}=0.10/0.05/0.01$, CBD $5\text{--}10\%$) & $17.9 / 0.9 / 0.0\%$ & $4.2 / 0.1 / 0.0\%$ & Weak dimming ($5\text{--}10\%$) / $50\%$ host dilution & $91.9\% / 54.6\%$ & $1.8\% / 11.0\%$ \\
\end{tabular}%
}\par
\vspace{6pt}

\resizebox{\linewidth}{!}{%
\begin{tabular}{@{}lcccc@{}}
\textbf{c, Strictly causal sequential Stage~I ($N_{\mathrm{bg}}=2\times 10^5$)} & $24\,\mathrm{h}$ (Argus only, 14 ep.) & $6\,\mathrm{h}$ (+24h Rubin, 29 ep.) & $1\,\mathrm{h}$ (+6h Rubin, 38 ep.) & Family-wise union \\
\midrule
E3 ($3\times 10^6\,\Msun$): TPR / FPR & $0.07\% / 6.5\times 10^{-5}$ & $67.0\% / 3.07\times 10^{-3}$ & $97.0\% / 2.20\times 10^{-4}$ & $97.1\% / 3.23\times 10^{-3}$ \\
E4 ($8\times 10^6\,\Msun$): TPR / FPR & $1.43\% / 4.0\times 10^{-5}$ & $98.8\% / 1.02\times 10^{-2}$ & $99.9\% / 3.73\times 10^{-3}$ & $99.9\% / 1.23\times 10^{-2}$ \\
\bottomrule
\end{tabular}%
}
\end{table}

\clearpage
\begin{table}[!t]
\centering
\caption{\textbf{Survey parameters and optical injection--recovery configuration.}
We simulate $10^6$ background quasars and $5{,}000$ isotropically inclined binaries in variable AGN hosts across $59$ epochs spanning $-3.5$ to $+7.2$ days relative to merger (with exact $1\,\mathrm{h}$ boxcar flux integration across Argus stacks).}
\label{tab:ext_setup}
\footnotesize
\setlength{\tabcolsep}{3pt}
\renewcommand{\arraystretch}{1.15}

\begin{tabular*}{\linewidth}{@{\extracolsep{\fill}}llll@{}}
\toprule
\textbf{Survey parameter} &
\textbf{Vera C.\ Rubin Observatory}\cite{Ivezic2019,Andreoni2022} &
\textbf{Argus Optical Array}\cite{Law2022argus} &
\textbf{NewAthena WFI}\cite{Piro2023} \\
\midrule
Declination & $[-80^\circ,+15^\circ]$ & $[-15^\circ,+90^\circ]$ & All declinations \\
Field of view & $9.6\,\mathrm{deg}^2$ & $\sim 8{,}000\,\mathrm{deg}^2$ & $0.4\,\mathrm{deg}^2$ \\
Duty cycle (independent) & $0.52$ & $0.49$ & $0.50$ (solar FoR) \\
Pointing overhead & $7\,\mathrm{s}$ (slew and readout) & No ToO slew & $4\,\mathrm{h}$ slew \\
\addlinespace[2pt]
Sensitivity$^{\mathrm{a}}$
 & $r=24.5$ ($30\,\mathrm{s}$) & $g=19.6$ ($1\,\mathrm{min}$)
 & $1.0\times10^{-16}$ ($50\,\mathrm{ks}$) \\
 & $r=25.5$ ($180\,\mathrm{s}$) & $g=21.8$ ($1\,\mathrm{h}$)
 & $6.0\times10^{-17}$ ($100\,\mathrm{ks}$) \\
 & & $g=22.8$ (1 night) & \\
\end{tabular*}\par
\vspace{8pt}

\resizebox{\linewidth}{!}{%
\begin{tabular}{@{}lcll@{}}
\textbf{Background model} & \textbf{Fraction} & \textbf{DRW timescale} & \textbf{Variability amplitude} \\
\midrule
Canonical DRW\cite{MacLeod2010} & $95\%$
 & $\log_{10}(\tau_{\mathrm{DRW}}/\mathrm{d})\sim\mathcal{N}(2.0,0.5)$, $[5,1000]\,\mathrm{d}$
 & $\log_{10}(\mathrm{SF}_\infty/\mathrm{mag})\sim\mathcal{N}(-0.70,0.25)$, $[0.05,0.80]$ \\
Flaring AGNs\cite{Graham2017} & $5\%$
 & $\tau_{\mathrm{DRW}}\in[1,10]\,\mathrm{d}$
 & $\mathrm{SF}_\infty\in[0.25,0.80]\,\mathrm{mag}$ \\
\end{tabular}%
}\par
\vspace{8pt}

\begin{tabular*}{\linewidth}{@{\extracolsep{\fill}}lccccc@{}}
\textbf{Binary signal (baseline)} & $f_{\mathrm{mini}}$ & $\cos\iota$
 & $A_{\mathrm{cbd}}$ & $\delta_{\mathrm{dim}}$ & $\phi_0$ \\
\midrule
Injected values & $0.30$ & $\mathcal{U}(-0.98,0.98)$
 & $\mathcal{U}(0.08,0.20)$ & $\mathcal{U}(0.22,0.40)$ & $\mathcal{U}(0,2\pi)$ \\
\end{tabular*}\par
\vspace{8pt}

\begin{tabular*}{\linewidth}{@{\extracolsep{\fill}}lllr@{}}
\textbf{Optical cadence} & \textbf{Time relative to merger} & \textbf{Sampling} & \textbf{Epochs} \\
\midrule
Argus & Nights $-3,-2,-1$ & 7 hourly boxcar stacks / night & 21 \\
Rubin & $[-23.5,-16.8]\,\mathrm{h}$ and $[-5.8,-0.5]\,\mathrm{h}$ & $30\,\mathrm{s}$ visits ($8+10$) & 18 \\
Argus and Rubin & Nights $+1,+2,+3,+5,+7$ & 2 per facility per night & 20 \\
\bottomrule
\end{tabular*}\par
\vspace{4pt}
\begin{minipage}{\linewidth}
\scriptsize\raggedright
All simulated footprints satisfy $|b|\geq 10^\circ$. Pre-merger WFI observations require $T_{\mathrm{avail}} = (\tpre - 4\,\mathrm{h} - t_{\mathrm{lat}})/N_{\mathrm{tiles}} \ge 0.5\,\mathrm{h}$ and $N_{\mathrm{tiles}}\leq 3$. $^{\mathrm{a}}$\,Optical depths are $5\sigma$ AB magnitudes; WFI limits are in $\mathrm{erg\,s^{-1}\,cm^{-2}}$ ($0.5\text{--}2\,\mathrm{keV}$).
\end{minipage}
\end{table}

\begin{table}[!t]
\centering
\caption{\textbf{Population models, NewAthena latency sensitivity, and joint GW+EM search thresholds.}
We simulate $10{,}000$ binaries per formation channel (Panel~\textbf{a}; sky, inclination, aligned spins, $\fedd$, and obscuration as in Methods). Panel~\textbf{b} quantifies NewAthena pre-merger four-year yields across alert-downlink latencies $t_{\mathrm{lat}}$ and sensitivity scaling exponents $\gamma$. Panel~\textbf{c} lists frequentist $\chi^2$ thresholds at nominal $\mathrm{FAP}=10^{-3}$ (Extended Data Fig.~\ref{fig:ext_joint}).}
\label{tab:ext_pop_joint}
\scriptsize
\setlength{\tabcolsep}{2.6pt}
\renewcommand{\arraystretch}{1.11}

\resizebox{\linewidth}{!}{%
\begin{tabular}{@{}lccc@{}}
\toprule
\textbf{a, MBHB formation channel ($N=10{,}000$ / channel)} & \textbf{PopIII} & \textbf{Q3-d} & \textbf{Q3-nod} \\
\midrule
Window rate ($\mathrm{yr}^{-1}$) / Expected in $4\,\mathrm{yr}$ & $45$ / $180$ & $8$ / $32$ & $120$ / $480$ \\
$\log_{10}(\Msrc/\Msun)$ mean, std, range & $5.45, 0.65, [4.5,7.3]$ & $6.35, 0.55, [5.3,7.6]$ & $6.15, 0.60, [5.0,7.6]$ \\
Mass ratio $q\in[0.10,0.99]$ / Redshift $\mathrm{Gamma}(k,\theta)$ & $\mathrm{Beta}(1.4,1.8)$ / $(3.48,0.804)$ & $\mathrm{Beta}(1.8,1.4)$ / $(2.98,0.637)$ & $\mathrm{Beta}(1.7,1.5)$ / $(3.19,0.784)$ \\
Redshift range / Gas-rich fraction & $[0.15,6.5]$ / $0.75$ & $[0.15,5.5]$ / $0.80$ & $[0.15,6.5]$ / $0.85$ \\
\end{tabular}%
}\par
\vspace{6pt}

\resizebox{\linewidth}{!}{%
\begin{tabular}{@{}lcccccc@{}}
\textbf{b, NewAthena pre-merger yields (HM)} & $t_{\mathrm{lat}}=0\,\mathrm{h}, T^{-0.50}$ & $t_{\mathrm{lat}}=0\,\mathrm{h}, T^{-0.74}$ & $t_{\mathrm{lat}}=1\,\mathrm{h}, T^{-0.50}$ & $t_{\mathrm{lat}}=1\,\mathrm{h}, T^{-0.74}$ & $t_{\mathrm{lat}}=2\,\mathrm{h}, T^{-0.50}$ & $t_{\mathrm{lat}}=4\,\mathrm{h}, T^{-0.50}$ \\
\midrule
\texttt{PopIII} / \texttt{Q3-d} / \texttt{Q3-nod} & $0.38$ / $0.25$ / $1.70$ & $0.32$ / $0.21$ / $1.30$ & $0.32$ / $0.18$ / $1.20$ & $0.28$ / $0.16$ / $0.94$ & $0.25$ / $0.09$ / $0.72$ & $0.24$ / $0.09$ / $0.72$ \\
\end{tabular}%
}\par
\vspace{6pt}

\resizebox{\linewidth}{!}{%
\begin{tabular}{@{}lccccccc@{}}
\textbf{c, Joint GW+EM frequentist scenarios} & $N_{\mathrm{eff}}$ & Null & Penalty & $2\mathcal{F}_{\mathrm{thr}}$ & $\rho_{\mathrm{thr}}$ & $\rho_{50\%}$ & Gain \\
\midrule
MBHB: Canonical blind / Idealized blind & --- / $10^{12}$ & $\chi^2_4$ & --- & $144.0 / 76.4$ & $12.0 / 8.7$ & $11.9 / 8.6$ & $1.0\times / 2.7\times$ \\
MBHB: Joint DRW chirp / EM-targeted quasar & $10^6 / 10^3$ & $\chi^2_4$ & $+6 / +4$ & $53.9 / 37.4$ & $7.3 / 6.1$ & $7.1 / 5.9$ & $4.6\times / 8.3\times$ \\
DWD: Blind / 100-WD cat. / Single / Eclipsing & $10^8 / 10^2 / 1 / 1$ & $\chi^2_4 / \chi^2_4 / \chi^2_4 / \chi^2_2$ & --- & $57.4 / 28.5 / 18.5 / 13.8$ & $7.6 / 5.3 / 4.3 / 3.7$ & $7.38 / 5.05 / 3.93 / 3.58$ & $1.0 / 1.46 / 1.88 / 2.06\times$ \\
\bottomrule
\end{tabular}%
}\par
\vspace{4pt}
\begin{minipage}{\linewidth}
\scriptsize\raggedright
MBHB gains give Euclidean search volumes $(\rho_{50\%,1}/\rho_{50\%,2})^3$ vs.\ canonical blind (Joint vs.\ idealized blind $= 1.73\times$; alert advances $1.4\text{--}15.6\,\mathrm{h}$ vs.\ canonical and $0.5\text{--}5.9\,\mathrm{h}$ vs.\ idealized blind). DWD thin-disk\cite{Korol2017} geometric GW-horizon upper bounds ($5\times 10^5$ draws) give $2.43\text{--}5.95\times$ ($1\,\mathrm{yr}$, $3\,\mathrm{kpc}$), $2.82\text{--}6.22\times$ ($4\,\mathrm{yr}$ confusion-adjusted, $5\,\mathrm{kpc}$), and $2.81\text{--}4.74\times$ ($4\,\mathrm{yr}$ exact $\sqrt{T}$, $6\,\mathrm{kpc}$).
\end{minipage}
\end{table}

\clearpage
\begin{table}[!t]
\centering
\caption{\textbf{Reproducibility parameters, well-specified $(2,2)$ controls, low-SNR calibration, and population ablation matrix.}
Panel~\textbf{a} lists full injection parameters for E1--E4, exact higher-mode residual norms $\rho_{\mathrm{extra}} = \|h_{\mathrm{HM}} - h_{22}\|$, and duplicate well-specified $(2,2)$-on-$(2,2)$ MCMC controls on identical foreground-cleaned streams. Panel~\textbf{b} reports the four additional well-specified low/moderate-SNR and high-$q$ calibration benchmarks ($\max\hat{R}\le 1.023$). Panel~\textbf{c} verifies that population Stage-II yields and HM gains are invariant across multiplier prescriptions, QLF models, and DRW timescales.}
\label{tab:ext_controls_cal}
\scriptsize
\setlength{\tabcolsep}{2.4pt}
\renewcommand{\arraystretch}{1.10}

\resizebox{\linewidth}{!}{%
\begin{tabular}{@{}lccccccccc@{}}
\toprule
\textbf{a, Benchmarks \& $(2,2)$-on-$(2,2)$ controls} & $q$ & $(\chi_1,\chi_2)$ & $(\mathrm{RA},\mathrm{Dec})^\circ$ & $(\cos\iota,\psi,\phi_0)$ & Seed & $\rho_{\mathrm{extra}}$ & Ctrl $A_{90}$ (R1/R2) & Ctrl $V_{90}$ [$\mathrm{Mpc}^3$] & Ctrl $\max\hat{R}$ \\
\midrule
E1 ($24\,\mathrm{h}$, $5\times 10^5$, $z=1.0$) & $0.50$ & $(0.35,-0.20)$ & $(320,-35)$ & $(0.55,0.7,1.2)$ & $101$ & $25.6$ & $19.4 / 6.8\,\degsq$ & $3.05 / 2.29\times 10^7$ & $1.012 / 1.028$ \\
E2 ($6\,\mathrm{h}$, $1.5\times 10^6$, $z=1.0$) & $0.40$ & $(0.30,-0.25)$ & $(330,-5)$ & $(0.50,1.1,2.3)$ & $102$ & $78.4$ & --- & --- & --- \\
E3 ($24\,\mathrm{h}$, $3\times 10^6$, $z=0.5$) & $0.40$ & $(0.25,-0.15)$ & $(345,+5)$ & $(0.45,0.9,0.8)$ & $103$ & $78.2$ & --- & --- & --- \\
E3 ($6\,\mathrm{h}$, $3\times 10^6$, $z=0.5$) & $0.40$ & $(0.25,-0.15)$ & $(345,+5)$ & $(0.45,0.9,0.8)$ & $103$ & $213.1$ & $50.3 / 51.1\,\degsq$ & $2.60 / 2.63\times 10^6$ & $1.019 / 1.014$ \\
E4 ($1\,\mathrm{h}$, $8\times 10^6$, $z=0.5$) & $0.40$ & $(0.40,-0.10)$ & $(160,-10)$ & $(0.55,0.6,1.7)$ & $104$ & $790.7$ & $127 / 1{,}126\,\degsq$ & $2.17\times 10^7$ (R1) & $1.021 / 1.023$ \\
\end{tabular}%
}\par
\vspace{6pt}

\resizebox{\linewidth}{!}{%
\begin{tabular}{@{}lccccccc@{}}
\textbf{b, Low/moderate-SNR \& high-$q$ calibration} & $(\Msrc, q, z, \tpre)$ & $\rho_{22} / \rho_{\mathrm{HM}}$ & Fisher $A_{90}$ ($22$/HM) & MCMC $A_{90}$ ($22$/HM) & HM $A_{90}$ ratio & HM $V_{90}$ ratio & Active modes (HM) \\
\midrule
\texttt{Cal1} (low SNR, bimodal) & $(5\times10^5, 0.50, 2.5, 24\,\mathrm{h})$ & $35.2 / 35.8$ & $460 / 342\,\degsq$ & $354 / 638\,\degsq$ & $1.86\times$ & $1.43\times$ & $2/8$ \\
\texttt{Cal2} (moderate SNR) & $(1.5\times10^6, 0.40, 2.5, 6\,\mathrm{h})$ & $64.1 / 68.3$ & $4{,}866 / 1{,}004\,\degsq$ & $400 / 147\,\degsq$ & $0.15\times$ & $0.05\times$ & $4/8$ \\
\texttt{Cal3} (heavy, $z=1.8$) & $(3.0\times10^6, 0.40, 1.8, 6\,\mathrm{h})$ & $86.9 / 94.0$ & $15{,}336 / 2{,}398\,\degsq$ & $940 / 575\,\degsq$ & $0.24\times$ & $0.24\times$ & $4/8$ \\
\texttt{Cal4} (near-equal mass) & $(2.0\times10^6, 0.85, 1.2, 6\,\mathrm{h})$ & $145.6 / 146.1$ & $648 / 140\,\degsq$ & $136 / 120\,\degsq$ & $0.86\times$ & $0.75\times$ & $3/8$ \\
\end{tabular}%
}\par
\vspace{6pt}

\resizebox{\linewidth}{!}{%
\begin{tabular}{@{}lccc@{}}
\textbf{c, Stage-II 4-yr yield sensitivity ($N=10{,}000$/ch.)} & \textbf{PopIII} $(2,2)\to\mathrm{HM}$ (gain) & \textbf{Q3-d} $(2,2)\to\mathrm{HM}$ (gain) & \textbf{Q3-nod} $(2,2)\to\mathrm{HM}$ (gain) \\
\midrule
Symmetric unit multipliers ($m_A=m_V=1$, GW-only) & $0.58 \to 0.91$ ($1.57\times$) & $0.57 \to 1.26$ ($2.22\times$) & $3.65 \to 9.21$ ($2.53\times$) \\
Symmetric SNR-tiered floor (identical for $22$ and HM) & $0.56 \to 0.84$ ($1.52\times$) & $0.54 \to 1.21$ ($2.26\times$) & $3.39 \to 8.72$ ($2.57\times$) \\
MCMC-calibrated + weak lensing (canonical, Table~\ref{tab:yields}) & $0.58 \to 0.89$ ($1.54\times$) & $0.56 \to 1.23$ ($2.18\times$) & $3.57 \to 8.91$ ($2.50\times$) \\
Canonical with pre-merger $V_{90}$ (no post-merger shrink) & $0.44 \to 0.71$ ($1.63\times$) & $0.30 \to 0.82$ ($2.77\times$) & $2.10 \to 5.64$ ($2.68\times$) \\
Canonical + Shen et al.\cite{Shen2020} QLF & $0.54 \to 0.88$ ($1.63\times$) & $0.54 \to 1.21$ ($2.25\times$) & $3.33 \to 8.73$ ($2.62\times$) \\
Canonical + Burke et al.\cite{Burke2021} short-$\tau$ DRW & $0.51 \to 0.85$ ($1.67\times$) & $0.49 \to 1.15$ ($2.33\times$) & $2.97 \to 8.27$ ($2.78\times$) \\
Canonical + Shen+2020 QLF + Burke+2021 DRW & $0.48 \to 0.83$ ($1.75\times$) & $0.46 \to 1.14$ ($2.47\times$) & $2.80 \to 8.01$ ($2.87\times$) \\
\bottomrule
\end{tabular}%
}\par
\vspace{4pt}
\begin{minipage}{\linewidth}
\scriptsize\raggedright
Software environment: \texttt{bbhx} 0.0.0, \texttt{gbgpu} 0.1, \texttt{Eryn} 0.2.0, \texttt{CuPy} 11.4.0, \texttt{PyTorch} 2.8.0, \texttt{Ultralytics} 8.4.51, \texttt{zuko} 1.5.0, \texttt{Astropy} 5.2.1, \texttt{healpy} 1.17.3, \texttt{SciPy} 1.13.1, \texttt{NumPy} 1.25.2. In E4 $(2,2)$-on-$(2,2)$, R2 populated all $8$ symmetric modes ($1{,}126\,\degsq$).
\end{minipage}
\end{table}

\clearpage
\renewcommand{\figurename}{Extended Data Fig.}
\setcounter{figure}{0}
\begin{figure}[!t]
\centering
\includegraphics[width=\linewidth]{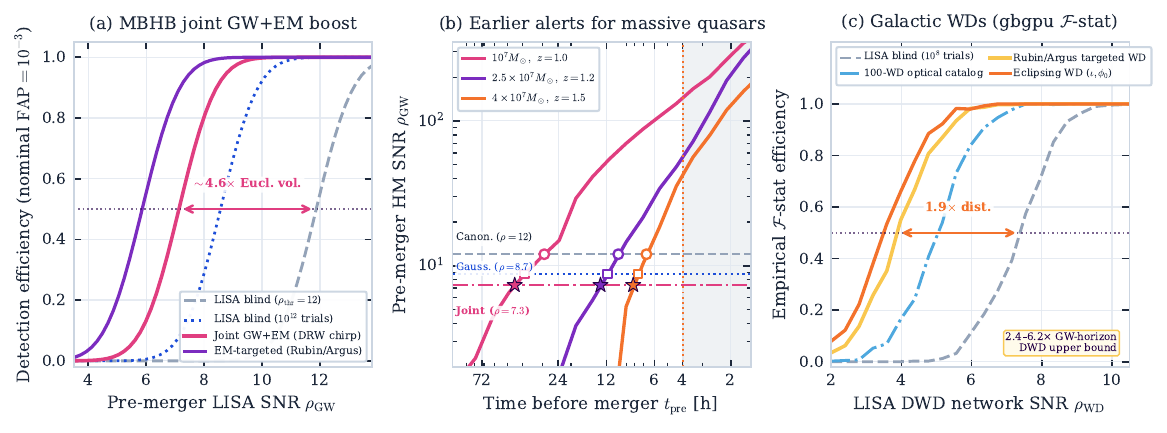}
\caption{\textbf{Optical observations can extend LISA's detection reach and enable earlier alerts.}
\textbf{a}, Under illustrative frequentist $\chi^2_4$ trial-factor scenarios, the joint GW+EM chirp search increases Euclidean search volume by $4.6\times$ relative to the canonical blind reference ($\rho_{\mathrm{thr}}=12$; $1.73\times$ vs.\ idealized Gaussian blind $\rho_{\mathrm{thr}}=8.7$).
\textbf{b}, Joint GW+EM searches (stars) reach threshold $1.4\text{--}15.6\,\mathrm{h}$ earlier than canonical blind searches (open circles) and $0.5\text{--}5.9\,\mathrm{h}$ earlier than idealized Gaussian searches (open squares) for three luminous quasars at $z=1.0\text{--}1.5$; vertical dotted line marks NewAthena's $4\,\mathrm{h}$ slew time.
\textbf{c}, Empirical \textsc{gbgpu} $\mathcal{F}$-statistic efficiencies across $400$ Galactic double white dwarfs; targeting an optically known binary extends GW distance reach by $1.9\times$ ($2.4\text{--}6.2\times$ geometric thin-disk GW-horizon upper bound prior to optical flux limits; Extended Data Table~\ref{tab:ext_pop_joint}).}
\label{fig:ext_joint}
\end{figure}

\end{document}